\pdfoutput=1
\documentclass[journal]{IEEEtran}
\usepackage{amsmath,amssymb,amsthm}
\usepackage{graphicx,booktabs,cite}
\usepackage[hidelinks]{hyperref}
\hypersetup{pdftitle={Output Feedback RISE Controllers With Exponential Tracking},pdfauthor={Omkar Sudhir Patil}}
\newtheoremstyle{stmt}{3pt}{3pt}{\itshape}{}{\bfseries}{:}{ }{}
\newtheoremstyle{note}{3pt}{3pt}{\normalfont}{}{\bfseries}{:}{ }{}
\theoremstyle{stmt}
\newtheorem{theorem}{Theorem}
\newtheorem{lemma}{Lemma}
\theoremstyle{note}
\newtheorem{remark}{Remark}
\DeclareMathOperator{\sgn}{sgn}
\DeclareMathOperator{\sat}{sat}
\begin{document}
\title{Output Feedback RISE Controllers With Exponential Tracking}
\author{Omkar Sudhir Patil\thanks{Omkar Sudhir Patil is with the Division of Electrical and Computer Engineering, Louisiana State University, Baton Rouge, LA 70803 USA (e-mail: opatil1@lsu.edu).}}
\markboth{}{Patil: Output Feedback RISE Controllers With Exponential Tracking}
\maketitle

\begin{abstract}
The robust integral of the sign of the error (RISE) control approach results in a continuous controller that yields exponential tracking error convergence despite the presence of time-varying and state-dependent disturbances. However, designing a RISE controller that yields exponential tracking error convergence using only output feedback (OFB), i.e., without velocity measurements, has been an open problem. In this article, a new design strategy is developed in which the unknown auxiliary error in the RISE controller is replaced by an estimate obtained from a velocity observer. Since the signum function in the RISE controller is evaluated at the estimated auxiliary error, the existing P-function-based analysis is not applicable. To overcome this challenge, an auxiliary signal is constructed whose time-derivative cancels the difference between the implemented signum function and a saturation function of the unknown auxiliary error. A new P-function is then developed for the combined observer and tracking error system. As a result, a Lyapunov-based analysis can be constructed that yields exponential convergence of the tracking errors. Comparative simulation results on a two-link manipulator and an unmanned underwater vehicle demonstrate the performance of the developed method. For the two-link manipulator, the developed method yields a root mean square (RMS) tracking error of $8.80\times10^{-4}$ deg, in comparison with $1.44$ deg when the signum term is removed from the controller.
\end{abstract}
\begin{IEEEkeywords}
Lyapunov-based methods, nonlinear control, output feedback, robust control.
\end{IEEEkeywords}

\section{Introduction}
\IEEEPARstart{T}{he} family of robust integral of the sign of the error (RISE) controllers provides a continuous control method that yields asymptotic tracking error convergence despite the presence of time-varying and state-dependent disturbances \cite{qu2002,xian2004rise,xian2004chapter,cai2006,patre2006,makkar2007,patre2008tcst}. RISE controllers have gained popularity due to their ability to implicitly learn and compensate for the uncertainty using a continuous control input. Specifically, RISE feedback has been combined with adaptive and neural network-based feedforward terms \cite{cai2006,patre2008tcst,patre2008tac,dierks2009}, and has been extended to systems with unknown state delays \cite{sharma2012,fischer2012delay}, actuator saturation \cite{fischer2014sat}, self-tuning control gains \cite{bidikli2014}, and nonsmooth or switched dynamics \cite{ting2023}. Time-varying input and state delays in uncertain nonlinear systems are compensated in \cite{kamalapurkar2016}. RISE controllers have also been developed for a variety of applications, including friction compensation \cite{makkar2007}, aircraft \cite{mackunis2010}, autonomous underwater vehicles \cite{fischer2014auv}, quadrotors \cite{zhao2015}, aerial manipulators \cite{lee2022}, mobile robot formations \cite{dierks2009}, and hydraulic systems \cite{yao2017}. In \cite{patil2022}, the tracking error convergence is also shown to be exponential, and the exponential tracking result is shown to also hold for systems involving state delays in \cite{patil2022delay} and actuator saturation in \cite{patil2025saturated}. The results in \cite{patil2022,patil2022delay,patil2025saturated} enable the stability analysis using a specialized function called the P-function, which is used in the candidate Lyapunov function to prove exponential tracking.

Although the results in \cite{patil2022,patil2022delay,patil2025saturated} provide exponential tracking error convergence, the development and analysis require full-state feedback, similar to the results in \cite{xian2004rise,cai2006,patre2008tcst,patre2008tac,fischer2014sat}. Specifically, for a second-order system, the signum function in the RISE controller is evaluated at an auxiliary error that contains the velocity, and the P-function is constructed using the same auxiliary error. Designing a RISE controller that yields exponential tracking error convergence using only output feedback (OFB), i.e., when only the position is measured, has been an open problem.

An OFB RISE controller is claimed in \cite{yang2023}. However, the controller and the observer in \cite{yang2023} require the signum functions of unknown signals, which are obtained using backward differences of the position over a sampling period, and the stability analysis is performed as if these signum functions were available. Therefore, the result in \cite{yang2023} is a state-feedback RISE controller with numerical differentiation posing as an OFB controller, and the claims of output feedback in \cite{yang2023} are misleading.

OFB controllers have also been developed in other contexts using different feedback structures. Second-order sliding-mode observers estimate the velocity in finite time \cite{davila2005}, and strict Lyapunov functions are available for the super-twisting algorithm \cite{moreno2012}. The discontinuous integral controller in \cite{moreno2015integral} combines non-Lipschitz homogeneous feedback with a continuous observer to yield finite-time stability.

The closest related result is the OFB controller in \cite{xian2004observer}, which yields semi-global asymptotic tracking for uncertain mechanical systems. In \cite{xian2004observer}, the integral of the signum function appears only in the velocity observer, whereas the controller itself involves a discontinuous sliding-mode term. Extending the approach in \cite{xian2004observer} to RISE controllers is challenging because the discontinuous term in \cite{xian2004observer} is evaluated at signals that are computed from the position and directly dominates the uncertainty, whereas the signum function in a RISE controller is integrated and is evaluated at an auxiliary error that contains the unknown velocity. Replacing the velocity with an observer estimate therefore couples two error systems that each involve the integral of a signum function.

Designing an OFB RISE controller is difficult for two reasons. First, let $e_2$ denote the auxiliary error that contains the unknown velocity, $\hat e_2$ denote its estimate, and $\tilde e_2=e_2-\hat e_2$ denote the estimation error. An OFB RISE controller can only implement $\sgn(\hat e_2)$, whereas the state-feedback analysis is based on $\sgn(e_2)$. The difference $\sgn(e_2)-\sgn(\hat e_2)$ does not vanish as $\tilde e_2$ becomes small, because the signs of $e_2$ and $\hat e_2$ can be different whenever $e_2$ is smaller in magnitude than $\tilde e_2$. Therefore, the difference cannot be bounded by a multiple of $\|\tilde e_2\|$ and treated as a vanishing perturbation, and it is unclear if the P-function introduced in \cite{patil2022} would preserve the exponential tracking guarantees. Second, the auxiliary function in a RISE error system contains the time-derivative of the uncertainty. When the uncertainty depends on the velocity, the auxiliary function depends on the acceleration, and hence on the control input and the velocity estimation error. As a result, the observer and the controller cannot be analyzed separately.

In this article, we present the first OFB RISE controller with exponential tracking guarantees. The controller has the structure of a state-feedback RISE controller in which the unknown auxiliary error is replaced by an estimate. The estimate is obtained from a velocity observer that involves the integral of the signum of the position estimation error, so that the control input is continuous and is computed using only the position and the reference trajectory. The resulting closed-loop system couples two RISE error systems, i.e., the observer error system and the tracking error system, where the estimation error of the observer appears in the argument of the signum function in the tracking error system. To overcome this challenge, we show that the implemented signum function can be expressed as $\sgn(\hat e_2)=\sat_a(e_2)+\dot\chi-\varepsilon$, where $\sat_a(e_2)$ denotes a saturation function of the unknown auxiliary error whose linear region has a width $a$ that shrinks as the observer errors converge, $\chi$ denotes an auxiliary signal that is bounded by the observer errors, and $\varepsilon$ denotes a residual that is bounded by the error states. The auxiliary signal $\chi$ is constructed by exploiting the signum term of the observer, which drives $\tilde e_2$ with a magnitude that is bounded from below whenever $\sgn(\hat e_2)$ and $\sgn(e_2)$ can be different. Since $\dot\chi$ is an exact time-derivative, $\chi$ is absorbed into the auxiliary error of the tracking error system, which yields the error system of a state-feedback RISE controller with $\sgn(e_2)$ replaced by the saturation function. Subsequently, we introduce a new P-function for the combined observer and tracking error system.

The resulting Lyapunov-based stability analysis guarantees the boundedness of all closed-loop signals and exponential tracking error convergence, where the set of stabilizing initial conditions can be made arbitrarily large by the selection of the gains. Comparative simulation results on a two-link manipulator and an unmanned underwater vehicle demonstrate that the developed method yields a root mean square (RMS) tracking error that is at least three orders of magnitude lower than the RMS tracking error obtained when the signum term is removed from the controller.

\section{Notation and Preliminaries}\label{sec:prelim}
The notation $\mathcal C^m$ denotes the space of functions whose derivatives through order $m$ are continuous. The $p$-norm is denoted by $\|\cdot\|_p$, and $\|\cdot\|$ denotes the 2-norm. The $i$th element of a vector $y\in\mathbb R^n$ is denoted by $y_i$. The notation $\overline{\mathrm{co}}A$ denotes the closed convex hull of the set $A$. The notation $B(y,\delta)$, for $y\in\mathbb R^n$ and $\delta>0$, is used to denote the set $\{\sigma\in\mathbb R^n:\|y-\sigma\|<\delta\}$. Consider a Lebesgue measurable and locally essentially bounded function $h:\mathbb R^n\times\mathbb R_{\ge0}\to\mathbb R^n$. The Filippov regularization of $h$ at $(y,t)\in\mathbb R^n\times\mathbb R_{\ge0}$ is defined as
\[
K[h](y,t)\triangleq\bigcap_{\delta>0}\ \bigcap_{mS=0}\overline{\mathrm{co}}\,h\big(B(y,\delta)\setminus S,t\big),
\]
where $\bigcap_{mS=0}$ denotes the intersection over all sets $S\subset\mathbb R^n$ of Lebesgue measure zero \cite[eq. (2b)]{paden1987}. The notation $\overset{\mathrm{a.a.t.}}{(\cdot)}$ implies that the relation $(\cdot)$ holds for almost all $t\in I$, given some interval $I$. A function $y:I_y\to\mathbb R^n$ is called a Filippov solution of $\dot y=h(y,t)$ on the interval $I_y\subseteq\mathbb R_{\ge0}$, if $y$ is absolutely continuous on $I_y$, and is a solution to the differential inclusion $\dot y\overset{\mathrm{a.a.t.}}{\in}K[h](y,t)$ \cite{filippov1988}. The signum function $\sgn:\mathbb R\to\mathbb R$ is defined as $\sgn(y)\triangleq1$ for $y>0$, $\sgn(0)\triangleq0$, and $\sgn(y)\triangleq-1$ for $y<0$, and the saturation function $\sat:\mathbb R\to\mathbb R$ is defined as $\sat(y)\triangleq\max\{-1,\min\{1,y\}\}$. Both functions are applied elementwise to vectors. Hence, for $y\in\mathbb R$, $K[\sgn](y)=\{\sgn(y)\}$ for $y\ne0$ and $K[\sgn](0)=[-1,1]$, and for $y\in\mathbb R^n$, $K[\sgn](y)=K[\sgn](y_1)\times\cdots\times K[\sgn](y_n)$.

\section{Control Design}\label{sec:design}
\subsection{Problem Statement}
Consider the nonlinear system
\begin{equation}\label{eq:plant}
\ddot x=f(x,\dot x,t)+u,
\end{equation}
where $x\in\mathbb R^n$ is the generalized position, $u\in\mathbb R^n$ is the control input, and $f:\mathbb R^n\times\mathbb R^n\times\mathbb R_{\ge0}\to\mathbb R^n$ is a $\mathcal C^2$ uncertainty such that the mappings $t\mapsto f(x,\dot x,t)$, $t\mapsto\nabla f(x,\dot x,t)$, and $t\mapsto\nabla^2f(x,\dot x,t)$ are uniformly bounded. The uncertainty $f$ includes state-dependent uncertainties and time-varying disturbances. Only the position $x$ can be measured, i.e., the velocity $\dot x$ is unknown. The dynamics in \eqref{eq:plant} include Euler-Lagrange systems with a known inertia matrix $M(x)$ using the input transformation $\tau=M(x)u$, where $\tau$ denotes the generalized force. The control objective is to design a continuous controller using only measurements of $x$ such that the tracking error
\begin{equation}\label{eq:e1}
e_1\triangleq x-x_d
\end{equation}
and its time-derivative exponentially converge to zero, where $x_d:\mathbb R_{\ge0}\to\mathbb R^n$ is a $\mathcal C^3$ reference trajectory such that $x_d$, $\dot x_d$, $\ddot x_d$, and $\dddot x_d$ are uniformly bounded.

\subsection{Control Development}
Let $I=[t_0,t_1)$ denote an interval of time during which solutions to the closed-loop error system in the subsequent development exist with some $t_0,t_1\in\mathbb R_{\ge0}$. To facilitate the subsequent development, let the auxiliary errors $e_2,r\in\mathbb R^n$ be defined as
\begin{align}
e_2&\triangleq\dot e_1+\alpha_1e_1,\label{eq:e2}\\
r&\triangleq\dot e_2+\alpha_2e_2,\label{eq:r}
\end{align}
where $\alpha_1,\alpha_2\in\mathbb R_{>0}$ are user-defined constants. In state-feedback RISE controllers, $e_2$ is available from sensor measurements and $r$ is used only in the analysis. Since $\dot x$ is unknown, $e_2$ is also unknown, and therefore an estimate of $e_2$ is used in the control design. Let $\hat x\in\mathbb R^n$ denote an estimate of $x$, and let the estimation error $\tilde x\in\mathbb R^n$ be defined as
\begin{equation}\label{eq:xtilde}
\tilde x\triangleq x-\hat x.
\end{equation}
The estimate $\hat x$ and an auxiliary term $\nu\in\mathbb R^n$ are designed as Filippov solutions to the observer
\begin{align}
\dot{\hat x}&=\nu+2\alpha_3\tilde x,\label{eq:obs1}\\
\dot\nu&=u+\big(\alpha_3^2+1\big)\tilde x+\beta_2\sgn(\tilde x),\label{eq:obs2}
\end{align}
where $\alpha_3,\beta_2\in\mathbb R_{>0}$ are constant observer gains that are designed subsequently. Since $x$ can be measured, the user can select $\hat x(t_0)=x(t_0)$. The observer in \eqref{eq:obs1} and \eqref{eq:obs2} has the structure of the velocity observer in \cite{xian2004observer} with the control input injected in \eqref{eq:obs2}. Based on \eqref{eq:e1} and \eqref{eq:e2}, the estimate $\hat e_2\in\mathbb R^n$ of $e_2$ is designed as
\begin{equation}\label{eq:e2hat}
\hat e_2\triangleq\nu+\alpha_3\tilde x-\dot x_d+\alpha_1e_1,
\end{equation}
where $\nu+\alpha_3\tilde x$ is the velocity estimate. The control input is designed as
\begin{equation}\label{eq:u}
u\triangleq\ddot x_d+\alpha_1^2e_1-(\alpha_1+\alpha_2)\hat e_2-\hat f,
\end{equation}
where the RISE term $\hat f\in\mathbb R^n$ is designed as
\begin{equation}\label{eq:Shat}
\hat f\triangleq k\hat e_2+\mu,
\end{equation}
and $\mu\in\mathbb R^n$ is designed as a Filippov solution to
\begin{equation}\label{eq:mu}
\dot\mu=k(\alpha_1+\alpha_2+k)\hat e_2+\beta_1\sgn(\hat e_2),
\end{equation}
where $k,\beta_1\in\mathbb R_{>0}$ are constant control gains that are designed subsequently. The signals in \eqref{eq:xtilde}-\eqref{eq:mu} are computed using only $x$, $x_d$, $\dot x_d$, and $\ddot x_d$. Additionally, the control input in \eqref{eq:u} is continuous because the signum functions appear only in the differential equations in \eqref{eq:obs2} and \eqref{eq:mu}. The controller in \eqref{eq:u}-\eqref{eq:mu} is a RISE controller in which $e_2$ is replaced by $\hat e_2$.

\subsection{Closed-Loop Error System}
Let the auxiliary estimation error $\tilde e_2\in\mathbb R^n$ be defined as
\begin{equation}\label{eq:e2tilde}
\tilde e_2\triangleq e_2-\hat e_2.
\end{equation}
Using \eqref{eq:e1}, \eqref{eq:e2}, and \eqref{eq:e2hat}, $\tilde e_2=\dot x-\nu-\alpha_3\tilde x$, i.e., $\tilde e_2$ is the velocity estimation error. Taking the time-derivatives of \eqref{eq:xtilde} and \eqref{eq:e2tilde} and substituting \eqref{eq:plant}, \eqref{eq:obs1}, and \eqref{eq:obs2} into the resultant expressions yields
\begin{align}
\dot{\tilde x}&=\tilde e_2-\alpha_3\tilde x,\label{eq:xtdot}\\
\dot{\tilde e}_2&\overset{\mathrm{a.a.t.}}{\in}f(x,\dot x,t)-\tilde x-\alpha_3\tilde e_2-\beta_2K[\sgn](\tilde x).\label{eq:obserr}
\end{align}
The control input does not appear in \eqref{eq:xtdot} and \eqref{eq:obserr}. Moreover, \eqref{eq:xtdot} and \eqref{eq:obserr} have the structure of a RISE error system, where $\tilde e_2=\dot{\tilde x}+\alpha_3\tilde x$ is the auxiliary error of $\tilde x$.

Taking the time-derivative of $e_2$ and substituting \eqref{eq:plant}-\eqref{eq:e2} into the resultant expression yields $\dot e_2=f(x,\dot x,t)+u-\ddot x_d-\alpha_1^2e_1+\alpha_1e_2$. Substituting \eqref{eq:u}, \eqref{eq:e2tilde}, and the expression for $\dot e_2$ into \eqref{eq:r} yields
\begin{equation}\label{eq:rexp}
r=f(x,\dot x,t)-\hat f+(\alpha_1+\alpha_2)\tilde e_2.
\end{equation}
The time-derivative of \eqref{eq:rexp} involves $\dot{\tilde e}_2$, and hence the signum term in \eqref{eq:obserr}. To facilitate the subsequent analysis, let $\zeta\in\mathbb R^n$ be defined as
\begin{equation}\label{eq:ra}
\zeta\triangleq r-(\alpha_1+\alpha_2+k)\tilde e_2.
\end{equation}
Based on \eqref{eq:Shat}, \eqref{eq:e2tilde}, and \eqref{eq:rexp}, $\zeta$ can be rewritten as
\begin{equation}\label{eq:ra2}
\zeta=f(x,\dot x,t)-\mu-ke_2.
\end{equation}
Using \eqref{eq:e2}, \eqref{eq:r}, and \eqref{eq:ra} yields
\begin{align}
\dot e_1&=e_2-\alpha_1e_1,\label{eq:e1dot}\\
\dot e_2&=\zeta-\alpha_2e_2+(\alpha_1+\alpha_2+k)\tilde e_2.\label{eq:e2dot0}
\end{align}
Since $\mu$ is a Filippov solution to \eqref{eq:mu}, $\dot\mu\overset{\mathrm{a.a.t.}}{\in}k(\alpha_1+\alpha_2+k)\hat e_2+\beta_1K[\sgn](\hat e_2)$. Taking the time-derivative of \eqref{eq:ra2} and substituting \eqref{eq:e2tilde} and \eqref{eq:e2dot0} into the resultant expression yields
\begin{equation}\label{eq:radot}
\dot\zeta\overset{\mathrm{a.a.t.}}{\in}N-k\zeta-k_ee_2-\beta_1K[\sgn](e_2-\tilde e_2),
\end{equation}
where $N\triangleq\frac{d}{dt}f(x,\dot x,t)$ and $k_e\triangleq k(\alpha_1+k)$. Equivalently, there exists a function $s:I\to\mathbb R^n$ such that $s_i\in K[\sgn](\hat e_{2,i})$ for all $i\in\{1,\ldots,n\}$, $\dot\mu\overset{\mathrm{a.a.t.}}{=}k(\alpha_1+\alpha_2+k)\hat e_2+\beta_1s$, and $\dot\zeta\overset{\mathrm{a.a.t.}}{=}N-k\zeta-k_ee_2-\beta_1s$. Therefore, $s_i=\sgn(\hat e_{2,i})$ when $\hat e_{2,i}\ne0$, and $s_i\in[-1,1]$ when $\hat e_{2,i}=0$. The purpose of the gain $k(\alpha_1+\alpha_2+k)$ in \eqref{eq:mu} is to cancel the terms involving $\tilde e_2$ in \eqref{eq:radot}. The error system in \eqref{eq:e2dot0} and \eqref{eq:radot} differs from the error system of a state-feedback RISE controller in two aspects. The estimation error $\tilde e_2$ appears in \eqref{eq:e2dot0}, and $K[\sgn]$ in \eqref{eq:radot} is evaluated at $e_2-\tilde e_2$.

To facilitate the subsequent analysis, let $f_B,N_B:\mathbb R_{\ge0}\to\mathbb R^n$ be defined as $f_B(t)\triangleq f(x_d(t),\dot x_d(t),t)$ and $N_B(t)\triangleq\dot f_B(t)$, and let $\tilde N\triangleq N-N_B$. Due to the fact that $f$ is $\mathcal C^2$ and $x_d$, $\dot x_d$, $\ddot x_d$, $\dddot x_d$, $t\mapsto f(x,\dot x,t)$, $t\mapsto\nabla f(x,\dot x,t)$, and $t\mapsto\nabla^2f(x,\dot x,t)$ are uniformly bounded, it follows that there exist known constants $\gamma_0,\gamma_1,\gamma_2\in\mathbb R_{>0}$ such that
\begin{equation}\label{eq:gamma}
\|f_B\|\le\gamma_0,\qquad\|N_B\|\le\gamma_1,\qquad\|\dot N_B\|\le\gamma_2.
\end{equation}
The following section provides a Lyapunov-based stability analysis to show exponential tracking error convergence guarantees with the developed controller.

\section{Stability Analysis}\label{sec:stability}
The stability analysis for RISE controllers typically involves the use of an auxiliary P-function \cite{xian2004rise}, and a state-dependent P-function was introduced in \cite{patil2022} to show exponential tracking error convergence. The subsequent analysis first uses the P-function in \cite{patil2022} for the observer error system, then constructs an auxiliary signal to account for the argument of the signum function in \eqref{eq:radot}, and then introduces a new P-function for the combined error system.

\subsection{Observer Error System}
Let $\delta\in\mathbb R$ be defined as $\delta\triangleq\beta_2-\gamma_0$, where $\beta_2$ is selected such that $\delta>0$. For each $i\in\{1,\ldots,n\}$, let $P_{o,i},V_{o,i},a_i:I\to\mathbb R_{\ge0}$ be defined as
\begin{align}
P_{o,i}&\triangleq\beta_2|\tilde x_i|-\tilde x_if_{B,i},\label{eq:Po}\\
V_{o,i}&\triangleq\frac12\tilde e_{2,i}^2+\frac12\tilde x_i^2+P_{o,i},\label{eq:Vo}\\
a_i&\triangleq\sqrt{2V_{o,i}},\label{eq:a}
\end{align}
and let $a\triangleq[a_1,\ldots,a_n]^\top$. The function in \eqref{eq:Po} is the P-function in \cite{patil2022} for the error system in \eqref{eq:xtdot} and \eqref{eq:obserr}. Using \eqref{eq:gamma} yields $P_{o,i}\ge\delta|\tilde x_i|$. Therefore, $V_{o,i}\ge0$ and $a_i$ is well defined. The following lemma establishes that $a_i$ bounds the estimation errors and decays at a rate determined by $\alpha_3$, up to the difference between $f$ and $f_B$.
\begin{lemma}\label{lem:obs}
Let $\alpha_3>\frac{\gamma_1}{\delta}$ and $\lambda_a\triangleq\frac12\big(\alpha_3-\frac{\gamma_1}{\delta}\big)$. Along every solution to the closed-loop error system, $a_i$ is locally absolutely continuous, $|\tilde x_i|\le a_i$, $|\tilde e_{2,i}|\le a_i$, and
\begin{align}\label{eq:adot}
-\Big(\alpha_3+\frac{\gamma_1}{2\delta}\Big)a_i-|f_i-f_{B,i}|&\overset{\mathrm{a.a.t.}}{\le}\dot a_i\nonumber\\
&\overset{\mathrm{a.a.t.}}{\le}-\lambda_aa_i+|f_i-f_{B,i}|,
\end{align}
where $f_i$ denotes the $i$th element of $f(x,\dot x,t)$.
\end{lemma}
\begin{proof}
The inequalities $|\tilde x_i|\le a_i$ and $|\tilde e_{2,i}|\le a_i$ follow from \eqref{eq:Vo} and \eqref{eq:a}, since $P_{o,i}\ge0$. The function $V_{o,i}$ is locally Lipschitz in $(\tilde x_i,\tilde e_{2,i},t)$, and is therefore locally absolutely continuous along the solutions. On any set of time-instants of positive Lebesgue measure where $\tilde x_i=0$, $\dot{\tilde x}_i\overset{\mathrm{a.a.t.}}{=}0$, and \eqref{eq:xtdot} yields $\tilde e_{2,i}=0$. Therefore, every element of $K[\sgn](\tilde x_i)$ is multiplied by zero in the time-derivative of $V_{o,i}$ on such a set. Taking the time-derivative of \eqref{eq:Vo} and substituting \eqref{eq:xtdot} and \eqref{eq:obserr} into the resultant expression yields
\begin{align}\label{eq:Vodot}
\dot V_{o,i}\overset{\mathrm{a.a.t.}}{=}{}&-\alpha_3\big(\tilde e_{2,i}^2+\tilde x_i^2\big)-\alpha_3P_{o,i}-\tilde x_iN_{B,i}\nonumber\\
&+\tilde e_{2,i}\big(f_i-f_{B,i}\big),
\end{align}
where the terms involving $\beta_2\sgn(\tilde x_i)\tilde e_{2,i}$ cancel. Using $|\tilde x_i|\le\frac{1}{\delta}V_{o,i}$, $|\tilde e_{2,i}|\le a_i$, and \eqref{eq:gamma} in \eqref{eq:Vodot} yields
\begin{align}\label{eq:Vobounds}
&-\Big(2\alpha_3+\frac{\gamma_1}{\delta}\Big)V_{o,i}-a_i|f_i-f_{B,i}|\overset{\mathrm{a.a.t.}}{\le}\dot V_{o,i}\nonumber\\
&\qquad\overset{\mathrm{a.a.t.}}{\le}-\Big(\alpha_3-\frac{\gamma_1}{\delta}\Big)V_{o,i}+a_i|f_i-f_{B,i}|.
\end{align}
On the open set of time-instants where $a_i>0$, dividing \eqref{eq:Vobounds} by $a_i$ and using $\dot a_i=\frac{1}{a_i}\dot V_{o,i}$ and $V_{o,i}=\frac12a_i^2$ yields \eqref{eq:adot}. On every compact subinterval of $I$, the bounds in \eqref{eq:adot} are bounded in magnitude by a constant. Since $a_i$ is continuous, is Lipschitz with that constant on each connected component of the set where $a_i>0$, and is zero on the complement, $a_i$ is Lipschitz on the subinterval. The time-derivative of an absolutely continuous function is zero for almost all time on each of its level sets. Therefore, \eqref{eq:adot} also holds for almost all time on the set where $a_i=0$.
\end{proof}
The condition $\alpha_3>\frac{\gamma_1}{\delta}$ can be rewritten as $\beta_2>\gamma_0+\frac{\gamma_1}{\alpha_3}$, which has the form of the gain condition for state-feedback RISE controllers, where $f_B$ and $N_B$ take the roles of the bounded auxiliary function and its time-derivative, respectively.

\subsection{Auxiliary Signal}\label{subsec:chi}
\begin{figure}[t]
\centering\includegraphics[width=\columnwidth]{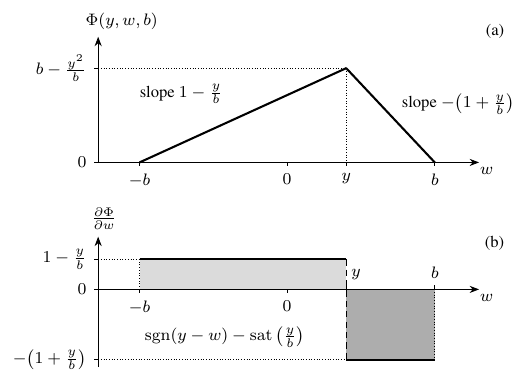}
\caption{The function $\Phi$ in \eqref{eq:Phi} for a fixed $y\in(-b,b)$. (a) $\Phi(y,w,b)$ as a function of $w$. (b) The partial derivative $\frac{\partial\Phi}{\partial w}=\sgn(y-w)-\sat(\frac yb)$ in \eqref{eq:Phipartials}. The two shaded areas in (b) are equal, and therefore $\Phi(y,-b,b)=\Phi(y,b,b)=0$.}
\label{fig:phi}
\end{figure}
The term $K[\sgn]$ in \eqref{eq:radot} is evaluated at $e_2-\tilde e_2$, whereas the P-function in \cite{patil2022} is constructed using the signum function of $e_2$. To overcome this challenge, let the function $\Phi$ be defined as
\begin{equation}\label{eq:Phi}
\Phi(y,w,b)\triangleq\max\Big\{0,\ b-\frac{yw}{b}-|y-w|\Big\}
\end{equation}
for all $y\in\mathbb R$, $b\in\mathbb R_{>0}$, and $w\in[-b,b]$. The function $\Phi$ is continuous. For $y\ge b$, the second argument of the maximum in \eqref{eq:Phi} is equal to $\frac1b(b-y)(b+w)\le0$, and for $y\le-b$, it is equal to $\frac1b(b+y)(b-w)\le0$. Therefore, $\Phi(y,w,b)=0$ for $|y|\ge b$. For $|y|<b$, the second argument is nonnegative, concave in $w$, attains its maximum $b-\frac{y^2}{b}$ at $w=y$, and is zero at $w=\pm b$. As a result,
\begin{equation}\label{eq:Phibounds}
0\le\Phi(y,w,b)\le b,\qquad\Phi(y,\pm b,b)=0.
\end{equation}
For $|y|<b$, $|w|<b$, and $y\ne w$, the partial derivatives of $\Phi$ are given by
\begin{align}\label{eq:Phipartials}
\frac{\partial\Phi}{\partial w}&=\sgn(y-w)-\sat\Big(\frac yb\Big),\nonumber\\
\frac{\partial\Phi}{\partial y}&=-\sgn(y-w)-\frac wb,\qquad\frac{\partial\Phi}{\partial b}=1+\frac{yw}{b^2},
\end{align}
and the magnitude of each partial derivative is bounded by $2$. Therefore, $\Phi$ is locally Lipschitz on its domain. Fig.~\ref{fig:phi} shows $\Phi$ and $\frac{\partial\Phi}{\partial w}$ as functions of $w$ for a fixed $y\in(-b,b)$. The design of $\Phi$ is motivated by the first expression in \eqref{eq:Phipartials}, i.e., the partial derivative of $\Phi$ with respect to $w$ is the difference between the signum function $\sgn(y-w)$ and the saturation function $\sat(\frac yb)$, where $\sat(\frac yb)$ is the mean value of $\sgn(y-s)$ over $s\in[-b,b]$. By Lemma~\ref{lem:obs}, $\tilde e_{2,i}\in[-a_i,a_i]$, and therefore $\Phi$ can be evaluated at $w=\tilde e_{2,i}$ and $b=a_i$.

The auxiliary signal $\chi\triangleq[\chi_1,\ldots,\chi_n]^\top\in\mathbb R^n$ is defined as
\begin{equation}\label{eq:chi}
\chi_i\triangleq-\frac{\sgn(\tilde x_i)\,\Phi(e_{2,i},\tilde e_{2,i},a_i)}{\beta_2-\sgn(\tilde x_i)f_{B,i}}
\end{equation}
when $a_i>0$, and $\chi_i\triangleq0$ when $a_i=0$. Using \eqref{eq:gamma}, the denominator in \eqref{eq:chi} satisfies $\delta\le\beta_2-\sgn(\tilde x_i)f_{B,i}\le\beta_2+\gamma_0$, i.e., the denominator is positive and bounded away from zero. For $\tilde x_i\ne0$, the denominator is equal to $|\frac{\partial P_{o,i}}{\partial\tilde x_i}|$ based on \eqref{eq:Po}. The definition in \eqref{eq:chi} is motivated by \eqref{eq:obserr}. Let $\psi_i\triangleq\beta_2\sgn(\tilde x_i)-f_{B,i}$ and $\vartheta_i\triangleq-\alpha_3\tilde e_{2,i}-\tilde x_i+f_i-f_{B,i}$. Consider the time-instants where $\tilde x_i\ne0$. At these time-instants, $\psi_i=\sgn(\tilde x_i)(\beta_2-\sgn(\tilde x_i)f_{B,i})$, $|\psi_i|\ge\delta$, $a_i>0$, and \eqref{eq:obserr} and \eqref{eq:chi} can be rewritten as
\begin{equation*}
\dot{\tilde e}_{2,i}=-\psi_i+\vartheta_i,\qquad\chi_i=-\frac{1}{\psi_i}\Phi(e_{2,i},\tilde e_{2,i},a_i).
\end{equation*}
The second argument of $\Phi$ in \eqref{eq:chi} is $w=\tilde e_{2,i}$, and $y-w=e_{2,i}-\tilde e_{2,i}=\hat e_{2,i}$ based on \eqref{eq:e2tilde}. When $|e_{2,i}|<a_i$ and $\hat e_{2,i}\ne0$, $\Phi$ is continuously differentiable in a neighborhood of $(e_{2,i},\tilde e_{2,i},a_i)$, and taking the time-derivative of $\chi_i=-\frac{1}{\psi_i}\Phi$ using the chain rule yields
\begin{align}\label{eq:chirule}
\dot\chi_i={}&-\frac{1}{\psi_i}\frac{\partial\Phi}{\partial w}\dot{\tilde e}_{2,i}-\frac{1}{\psi_i}\Big(\frac{\partial\Phi}{\partial y}\dot e_{2,i}+\frac{\partial\Phi}{\partial b}\dot a_i\Big)\nonumber\\
&+\frac{\dot\psi_i}{\psi_i^2}\Phi,
\end{align}
where $\Phi$ and its partial derivatives are evaluated at $(e_{2,i},\tilde e_{2,i},a_i)$. Using the first expression in \eqref{eq:Phipartials}, the first term on the right-hand side is given by
\begin{align}\label{eq:chifirst}
-\frac{1}{\psi_i}\frac{\partial\Phi}{\partial w}\dot{\tilde e}_{2,i}={}&-\frac{1}{\psi_i}\Big(\sgn(\hat e_{2,i})-\sat\Big(\frac{e_{2,i}}{a_i}\Big)\Big)(-\psi_i+\vartheta_i)\nonumber\\
={}&\sgn(\hat e_{2,i})-\sat\Big(\frac{e_{2,i}}{a_i}\Big)\nonumber\\
&-\frac{\vartheta_i}{\psi_i}\Big(\sgn(\hat e_{2,i})-\sat\Big(\frac{e_{2,i}}{a_i}\Big)\Big),
\end{align}
i.e., the factor $-\frac{1}{\psi_i}$ in $\chi_i$ cancels the term $-\psi_i$ in $\dot{\tilde e}_{2,i}$, which yields the difference between the implemented signum function $\sgn(\hat e_{2,i})$ and the saturation function $\sat(\frac{e_{2,i}}{a_i})$ of the unknown auxiliary error. The remaining terms in $\dot\chi_i$ are collected in a residual, which is denoted by $\varepsilon_i$ and bounded in the subsequent lemma. The remaining cases, including $\tilde x_i=0$, are also addressed in the subsequent lemma. When $\tilde x_i=0$, \eqref{eq:Vo} and \eqref{eq:a} yield $a_i=|\tilde e_{2,i}|$, and \eqref{eq:Phibounds} yields $\chi_i=0$. Therefore, $\chi_i$ is continuous when $\tilde x_i$ changes sign. The signal $\chi$ is unknown and is used only in the analysis. The following lemma provides the time-derivative of $\chi_i$.
\begin{lemma}\label{lem:chi}
Let $\alpha_3>\frac{\gamma_1}{\delta}$. Along every solution to the closed-loop error system, $\chi_i$ is locally absolutely continuous, $|\chi_i|\le\frac{1}{\delta}a_i$, and there exists a function $\varepsilon_i:I\to\mathbb R$ such that
\begin{equation}\label{eq:chidot}
\dot\chi_i\overset{\mathrm{a.a.t.}}{=}s_i-\sat\Big(\frac{e_{2,i}}{a_i}\Big)+\varepsilon_i
\end{equation}
and
\begin{equation}\label{eq:epsbound}
|\varepsilon_i|\overset{\mathrm{a.a.t.}}{\le}\frac{2}{\delta}\big(|\vartheta_i|+|\dot a_i|+|\dot e_{2,i}|\big)+\frac{\gamma_1}{\delta^2}a_i,
\end{equation}
where $s_i\in K[\sgn](\hat e_{2,i})$ denotes the $i$th element of the function $s$ introduced after \eqref{eq:radot}, and $\sat(\frac{e_{2,i}}{a_i})\triangleq s_i$ when $a_i=0$.
\end{lemma}
\begin{proof}
When $\tilde x_i\ne0$, $|\psi_i|=\beta_2-\sgn(\tilde x_i)f_{B,i}\ge\delta$ and $\chi_i=-\frac{1}{\psi_i}\Phi$ based on \eqref{eq:chi}. Therefore, the bound $|\chi_i|\le\frac{1}{\delta}a_i$ follows from \eqref{eq:Phibounds} when $\tilde x_i\ne0$, and it holds trivially when $\tilde x_i=0$ because $\chi_i=0$.

Consider the open set of time-instants $\mathcal T_i\subseteq I$ where $\tilde x_i\ne0$. On $\mathcal T_i$, \eqref{eq:Vo} and \eqref{eq:a} yield $|\tilde e_{2,i}|<a_i$, the sign of $\tilde x_i$ is constant on each connected component, $\dot{\tilde e}_{2,i}=-\psi_i+\vartheta_i$, and $\dot\psi_i=-N_{B,i}$. Since $\Phi$ is locally Lipschitz and $e_{2,i}$, $\tilde e_{2,i}$, and $a_i$ are locally absolutely continuous, $\Phi(e_{2,i},\tilde e_{2,i},a_i)$ and $\chi_i$ are locally absolutely continuous on $\mathcal T_i$. The following three cases are considered.

Case 1: $|e_{2,i}|<a_i$ and $\hat e_{2,i}\ne0$. Substituting the first equality in \eqref{eq:chifirst} and $\dot\psi_i=-N_{B,i}$ into \eqref{eq:chirule} yields
\begin{align}\label{eq:chichain}
\dot\chi_i={}&-\frac{1}{\psi_i}\Big(\sgn(\hat e_{2,i})-\sat\Big(\frac{e_{2,i}}{a_i}\Big)\Big)(-\psi_i+\vartheta_i)\nonumber\\
&-\frac{1}{\psi_i}\Big(\frac{\partial\Phi}{\partial y}\dot e_{2,i}+\frac{\partial\Phi}{\partial b}\dot a_i\Big)-\frac{1}{\psi_i^2}\Phi N_{B,i},
\end{align}
which is \eqref{eq:chidot} with $s_i=\sgn(\hat e_{2,i})$ and
\begin{align}\label{eq:eps}
\varepsilon_i={}&-\frac{1}{\psi_i}\Big(\sgn(\hat e_{2,i})-\sat\Big(\frac{e_{2,i}}{a_i}\Big)\Big)\vartheta_i\nonumber\\
&-\frac{1}{\psi_i}\Big(\frac{\partial\Phi}{\partial y}\dot e_{2,i}+\frac{\partial\Phi}{\partial b}\dot a_i\Big)-\frac{1}{\psi_i^2}\Phi N_{B,i}.
\end{align}
Since $|e_{2,i}|<a_i$ and $|\tilde e_{2,i}|<a_i$, \eqref{eq:Phipartials} yields $|\sgn(\hat e_{2,i})-\sat(\frac{e_{2,i}}{a_i})|\le2$, $|\frac{\partial\Phi}{\partial y}|\le1+\frac{|\tilde e_{2,i}|}{a_i}\le2$, and $|\frac{\partial\Phi}{\partial b}|\le1+\frac{|e_{2,i}||\tilde e_{2,i}|}{a_i^2}\le2$. Additionally, $0\le\Phi\le a_i$ based on \eqref{eq:Phibounds}, $|N_{B,i}|\le\gamma_1$ based on \eqref{eq:gamma}, and $|\psi_i|\ge\delta$. Therefore, applying the triangle inequality to \eqref{eq:eps} yields
\begin{align}\label{eq:epschain}
|\varepsilon_i|\le{}&\frac{1}{|\psi_i|}\Big(\Big|\sgn(\hat e_{2,i})-\sat\Big(\frac{e_{2,i}}{a_i}\Big)\Big||\vartheta_i|+\Big|\frac{\partial\Phi}{\partial y}\Big||\dot e_{2,i}|\nonumber\\
&+\Big|\frac{\partial\Phi}{\partial b}\Big||\dot a_i|\Big)+\frac{1}{\psi_i^2}\Phi|N_{B,i}|\nonumber\\
\le{}&\frac{2}{\delta}|\vartheta_i|+\frac{2}{\delta}|\dot e_{2,i}|+\frac{2}{\delta}|\dot a_i|+\frac{\gamma_1}{\delta^2}a_i,
\end{align}
which is the bound in \eqref{eq:epsbound}.

Case 2: $|e_{2,i}|<a_i$ and $\hat e_{2,i}=0$. Based on \eqref{eq:Phi}, $\Phi=a_i-\frac{1}{a_i}e_{2,i}\tilde e_{2,i}-|\hat e_{2,i}|$. Since $\hat e_{2,i}$ is absolutely continuous, $\dot{\hat e}_{2,i}=0$ for almost all time on the set where $\hat e_{2,i}=0$. Therefore, the time-derivative of $|\hat e_{2,i}|$ is zero for almost all time on this set, and it is equal to the product of $\dot{\hat e}_{2,i}=\dot e_{2,i}-\dot{\tilde e}_{2,i}$ and any element of $K[\sgn](0)$. As a result, \eqref{eq:chichain} and \eqref{eq:eps} hold for almost all time on this set with $\sgn(\hat e_{2,i})$ replaced by $s_i\in K[\sgn](0)=[-1,1]$, i.e., \eqref{eq:chidot} holds in Case 2 with $\varepsilon_i$ given by \eqref{eq:eps} after this replacement. Since $|s_i|\le1$, $|e_{2,i}|<a_i$, and $|\tilde e_{2,i}|<a_i$, the terms in \eqref{eq:eps} that involve $s_i$ satisfy $|s_i-\sat(\frac{e_{2,i}}{a_i})|\le2$ and $|\frac{\partial\Phi}{\partial y}|=|-s_i-\frac{\tilde e_{2,i}}{a_i}|\le2$, and the remaining bounds used in Case 1 do not involve $s_i$. Therefore, \eqref{eq:epschain} also holds in Case 2, and hence the bound in \eqref{eq:epsbound} holds in Case 2.

Case 3: $|e_{2,i}|\ge a_i$. Since $|\tilde e_{2,i}|<a_i$, it follows that $\hat e_{2,i}\ne0$ and $s_i=\sgn(\hat e_{2,i})=\sgn(e_{2,i})=\sat(\frac{e_{2,i}}{a_i})$. Based on \eqref{eq:Phi}, $\Phi(e_{2,i},\tilde e_{2,i},a_i)=0$ on this set, which is a level set of an absolutely continuous function. Therefore, $\dot\chi_i=0$ for almost all time on this set, and \eqref{eq:chidot} holds with $\varepsilon_i=0$.

Consider the set of time-instants where $\tilde x_i=0$. On any subset of positive Lebesgue measure, $\dot{\tilde x}_i\overset{\mathrm{a.a.t.}}{=}0$, and \eqref{eq:xtdot} yields $\tilde e_{2,i}=0$ and $a_i=0$. On every compact subinterval of $I$, $\dot\chi_i$ is bounded on $\mathcal T_i$ based on \eqref{eq:chidot}, \eqref{eq:epsbound}, and Lemma~\ref{lem:obs}. The signal $\chi_i$ is continuous on $I$ because $\Phi$ is continuous, $\chi_i=0$ when $\tilde x_i=0$, and $|\chi_i|\le\frac{1}{\delta}a_i$. Since $\chi_i$ is continuous, is Lipschitz with a common constant on each connected component of $\mathcal T_i$, and is zero on the complement of $\mathcal T_i$, $\chi_i$ is Lipschitz on the subinterval. Therefore, $\dot\chi_i=0$ for almost all time on the set where $\tilde x_i=0$, and \eqref{eq:chidot} holds on this set with $\varepsilon_i=0$, since $\sat(\frac{e_{2,i}}{a_i})=s_i$ when $a_i=0$.
\end{proof}

\subsection{Modified Error System}
Let the auxiliary error $\eta\in\mathbb R^n$ be defined as
\begin{equation}\label{eq:eta}
\eta\triangleq \zeta+\beta_1\chi.
\end{equation}
Additionally, let $\sat_a(e_2)\triangleq[\sat(\frac{e_{2,1}}{a_1}),\ldots,\sat(\frac{e_{2,n}}{a_n})]^\top$ and $\varepsilon\triangleq[\varepsilon_1,\ldots,\varepsilon_n]^\top$. Substituting \eqref{eq:eta} into \eqref{eq:e2dot0}, and taking the time-derivative of \eqref{eq:eta} and substituting $\dot\zeta\overset{\mathrm{a.a.t.}}{=}N-k\zeta-k_ee_2-\beta_1s$ and \eqref{eq:chidot} into the resultant expression, where the terms involving $s$ cancel, yields
\begin{align}
\dot e_2&=\eta-\alpha_2e_2+d_1,\label{eq:e2dot}\\
\dot\eta&\overset{\mathrm{a.a.t.}}{=}-k\eta-k_ee_2+N_B+\tilde N-\beta_1\sat_a(e_2)+d_2,\label{eq:etadot}
\end{align}
where $d_1\triangleq(\alpha_1+\alpha_2+k)\tilde e_2-\beta_1\chi$ and $d_2\triangleq k\beta_1\chi+\beta_1\varepsilon$. The error system in \eqref{eq:e2dot} and \eqref{eq:etadot} has the structure of the error system of a state-feedback RISE controller in which $\eta$ takes the role of $r$, $\sgn(e_2)$ is replaced by $\sat_a(e_2)$, and the effect of the estimation errors is collected in $d_1$ and $d_2$.

To facilitate the subsequent analysis, let $z\in\mathbb R^{2n}$ be defined as $z\triangleq[e_1^\top\ e_2^\top]^\top$. Since $x=x_d+e_1$ and $\dot x=\dot x_d+e_2-\alpha_1e_1$, and $t\mapsto\nabla f(x,\dot x,t)$ is uniformly bounded, the difference between $f$ and $f_B$ can be bounded using the mean-value theorem-based inequality in \cite[Lemma 5]{kamalapurkar2014} as
\begin{equation}\label{eq:rhof}
\|f(x,\dot x,t)-f_B\|_1\le\rho_1(\|z\|)\|z\|,
\end{equation}
where $\rho_1:\mathbb R_{\ge0}\to\mathbb R_{\ge0}$ is a positive strictly increasing function. Let $c_d,c_o\in\mathbb R_{>0}$ be defined as $c_d\triangleq\alpha_1+\alpha_2+k+1$ and
\begin{equation}\label{eq:co}
c_o\triangleq\frac{k\beta_1}{\delta}+\frac{2\beta_1}{\delta}(2\alpha_3+1+c_d)+\frac{2\beta_1\gamma_1}{\delta^2}.
\end{equation}
The following lemma provides bounds on $d_1$, $d_2$, and $\tilde N$.
\begin{lemma}\label{lem:bounds}
Let $\alpha_3>\frac{\gamma_1}{\delta}$, $\delta\ge2\beta_1$, and $c_o\le1$. Then,
\begin{align}
|d_{1,i}|&\le c_da_i,\label{eq:d1}\\
\|d_2\|&\overset{\mathrm{a.a.t.}}{\le}\|\eta\|+\alpha_2\|e_2\|+2\rho_1(\|z\|)\|z\|+\|a\|_1.\label{eq:d2}
\end{align}
Additionally, there exist positive strictly increasing functions $\rho_2,\rho_3:\mathbb R_{\ge0}\to\mathbb R_{\ge0}$ such that
\begin{equation}\label{eq:Ntilde}
\|\tilde N\|\overset{\mathrm{a.a.t.}}{\le}\rho_2(\|z\|)\|z\|+\rho_3(\|z\|)\big(\|\eta\|+c_d\|a\|_1\big).
\end{equation}
The functions $\rho_1$, $\rho_2$, and $\rho_3$ are independent of the gains $k$, $\beta_1$, $\alpha_3$, and $\beta_2$.
\end{lemma}
\begin{proof}
Using Lemmas~\ref{lem:obs} and \ref{lem:chi} and $\frac{\beta_1}{\delta}\le\frac12$ yields $|d_{1,i}|\le(\alpha_1+\alpha_2+k)a_i+\frac{\beta_1}{\delta}a_i\le c_da_i$. Using \eqref{eq:e2dot} and \eqref{eq:d1} yields $|\dot e_{2,i}|\le|\eta_i|+\alpha_2|e_{2,i}|+c_da_i$. Additionally, $|\vartheta_i|\le(\alpha_3+1)a_i+|f_i-f_{B,i}|$. Substituting these bounds and the bound $|\dot a_i|\le(\alpha_3+\frac{\gamma_1}{2\delta})a_i+|f_i-f_{B,i}|$ from \eqref{eq:adot} into \eqref{eq:epsbound} and using \eqref{eq:co} yields
\[
|d_{2,i}|\overset{\mathrm{a.a.t.}}{\le}\frac{2\beta_1}{\delta}\big(|\eta_i|+\alpha_2|e_{2,i}|+2|f_i-f_{B,i}|\big)+c_oa_i.
\]
Therefore, \eqref{eq:d2} follows from $\frac{2\beta_1}{\delta}\le1$, $c_o\le1$, $\|\cdot\|\le\|\cdot\|_1$, and \eqref{eq:rhof}.

Using \eqref{eq:e1dot} and \eqref{eq:e2dot} yields $\ddot x=\ddot x_d+\alpha_1^2e_1-(\alpha_1+\alpha_2)e_2+\eta+d_1$. Let $h_N(x,\dot x,t)\triangleq\frac{\partial f}{\partial x}\dot x+\frac{\partial f}{\partial\dot x}\ddot x_d+\frac{\partial f}{\partial t}$, where the partial derivatives are evaluated at $(x,\dot x,t)$. Then, $h_N(x_d,\dot x_d,t)=N_B$ and
\begin{align*}
\tilde N={}&h_N(x,\dot x,t)-h_N(x_d,\dot x_d,t)\\
&+\frac{\partial f}{\partial\dot x}\big(\alpha_1^2e_1-(\alpha_1+\alpha_2)e_2+\eta+d_1\big).
\end{align*}
Since $t\mapsto\nabla^2f(x,\dot x,t)$ is uniformly bounded, the first difference can be bounded using \cite[Lemma 5]{kamalapurkar2014} by $\|z\|$ multiplied by a positive strictly increasing function of $\|z\|$. Let $\rho_3(\|z\|)$ denote a bound on $\|\frac{\partial f}{\partial\dot x}\|$. Therefore, using \eqref{eq:d1} yields \eqref{eq:Ntilde}. The functions $\rho_1$, $\rho_2$, and $\rho_3$ are obtained using the bounds on $f$ and the reference trajectory, $\alpha_1$, and $\alpha_2$.
\end{proof}

\subsection{P-Function}
For all $y\in\mathbb R$ and $b\in\mathbb R_{\ge0}$, let the function $U$ be defined as
\begin{equation}\label{eq:U}
U(y,b)\triangleq\begin{cases}\dfrac{\beta_1y^2}{2b},&|y|<b,\\[2mm]\beta_1\Big(|y|-\dfrac b2\Big),&|y|\ge b.\end{cases}
\end{equation}
For $b>0$, $U$ is continuously differentiable with
\begin{equation}\label{eq:Upartials}
\frac{\partial U}{\partial y}=\beta_1\sat\Big(\frac yb\Big),\qquad\frac{\partial U}{\partial b}=-\frac{\beta_1}{2}\sat^2\Big(\frac yb\Big).
\end{equation}
Additionally, $U(y,0)=\beta_1|y|$, and
\begin{equation}\label{eq:Ubounds}
\beta_1|y|-\frac{\beta_1}{2}b\le U(y,b)\le\beta_1|y|
\end{equation}
for all $b\in\mathbb R_{\ge0}$. Similar to \cite{patil2022}, we introduce the P-function $P:I\to\mathbb R_{\ge0}$ defined as
\begin{equation}\label{eq:P}
P\triangleq\sum_{i=1}^nU(e_{2,i},a_i)-e_2^\top N_B+\beta_1\|a\|_1.
\end{equation}
When velocity measurements are available, $a=0$ and \eqref{eq:P} reduces to $\beta_1\|e_2\|_1-e_2^\top N_B$, which is the state-dependent term of the P-function in \cite{patil2022}. The term $\beta_1\|a\|_1$ compensates for the term $-\frac{\beta_1}{2}b$ in \eqref{eq:Ubounds} and contributes a negative term involving $\|a\|_1$ in the subsequent analysis. Using \eqref{eq:gamma} and \eqref{eq:Ubounds} yields
\begin{align}\label{eq:Pbound}
(\beta_1-\gamma_1)\|e_2\|_1+\frac{\beta_1}{2}\|a\|_1&\le P\nonumber\\
&\le(\beta_1+\gamma_1)\|e_2\|_1+\beta_1\|a\|_1.
\end{align}
Therefore, $P\ge0$ for all $t\in I$ when $\beta_1>\gamma_1$.

Since $U$ is Lipschitz on $\mathbb R\times\mathbb R_{\ge0}$, and $e_2$ and $a$ are locally absolutely continuous based on Lemma~\ref{lem:obs}, $P$ is locally absolutely continuous on $I$. Taking the time-derivative of \eqref{eq:P}, using \eqref{eq:Upartials}, and substituting \eqref{eq:e2dot} into the resultant expression yields
\begin{align}\label{eq:Pdot}
\dot P\overset{\mathrm{a.a.t.}}{=}{}&\dot e_2^\top\big(\beta_1\sat_a(e_2)-N_B\big)-e_2^\top\dot N_B\nonumber\\
&+\sum_{i=1}^n\Big(\beta_1-\frac{\beta_1}{2}\sat^2\Big(\frac{e_{2,i}}{a_i}\Big)\Big)\dot a_i\nonumber\\
={}&\eta^\top\big(\beta_1\sat_a(e_2)-N_B\big)-\alpha_2e_2^\top\big(\beta_1\sat_a(e_2)-N_B\big)\nonumber\\
&+d_1^\top\big(\beta_1\sat_a(e_2)-N_B\big)-e_2^\top\dot N_B\nonumber\\
&+\sum_{i=1}^n\Big(\beta_1-\frac{\beta_1}{2}\sat^2\Big(\frac{e_{2,i}}{a_i}\Big)\Big)\dot a_i.
\end{align}
On the set of time-instants where $a_i>0$, the terms involving $U$ in \eqref{eq:Pdot} follow from the chain rule, since $U$ is continuously differentiable for $b>0$. On the set where $a_i=0$, $\dot a_i\overset{\mathrm{a.a.t.}}{=}0$, $\tilde e_{2,i}=0$, and $U(e_{2,i},0)=\beta_1|e_{2,i}|$. If $e_{2,i}\ne0$, then the time-derivative of $U$ is $\beta_1\sgn(e_{2,i})\dot e_{2,i}$ and $s_i=\sgn(\hat e_{2,i})=\sgn(e_{2,i})$. If $e_{2,i}=0$ on a subset of positive Lebesgue measure, then $\dot e_{2,i}\overset{\mathrm{a.a.t.}}{=}0$ on that subset. Therefore, \eqref{eq:Pdot} holds on the set where $a_i=0$ with $\sat(\frac{e_{2,i}}{a_i})=s_i$, as defined in Lemma~\ref{lem:chi}. In the subsequent stability analysis, the term $\eta^\top(\beta_1\sat_a(e_2)-N_B)$ in \eqref{eq:Pdot} cancels the term $\eta^\top(N_B-\beta_1\sat_a(e_2))$ resulting from \eqref{eq:etadot}, the term $-\alpha_2e_2^\top(\beta_1\sat_a(e_2)-N_B)$ provides a negative term involving $\|e_2\|_1$ when $\beta_1>\gamma_1$, and the term $d_1^\top(\beta_1\sat_a(e_2)-N_B)$ is bounded using the bound on $d_1$ in \eqref{eq:d1}.

\subsection{Main Result}
To state the main result of this article, the following definitions are introduced. Let $\lambda_V\in\mathbb R_{>0}$ be the desired rate of convergence, $\omega\in\mathbb R_{>0}$ be a user-defined constant, and $\rho:\mathbb R_{\ge0}\to\mathbb R_{\ge0}$ be the positive strictly increasing function defined as $\rho(\cdot)\triangleq\rho_3(\cdot)+\frac12\big(\rho_2(\cdot)+2\rho_1(\cdot)\big)^2$. Let the constants $\kappa,c_4,c_5\in\mathbb R_{>0}$ be defined as $\kappa\triangleq\beta_1\rho_1(\omega)$, $c_4\triangleq\frac14\alpha_2\beta_1+(\beta_1+\gamma_1)c_d$, and $c_5\triangleq k_e\big((1+\rho_3(\omega))c_d+1\big)$. The gains are selected according to the gain conditions
\begin{align}
\alpha_1&\ge2\lambda_V+1,\label{eq:g1}\\
\alpha_2&\ge\lambda_V+1,\label{eq:g2}\\
\beta_1&>\gamma_1,\quad\alpha_2>\frac{\gamma_2+2\beta_1\rho_1(\omega)+2\lambda_V(\beta_1+\gamma_1)}{\beta_1-\gamma_1},\label{eq:g3}\\
k&\ge\lambda_V+1+\frac{\alpha_2}{2}+\rho(\omega),\label{eq:g4}\\
\alpha_3&\ge16\lambda_V+\frac{8}{\beta_1}(c_4+c_5\omega),\label{eq:g5}\\
\beta_2&\ge\gamma_0+\max\Big\{\frac{2\gamma_1}{\alpha_3},\,\beta_1c_6\Big\},\label{eq:g6}
\end{align}
where $c_6\triangleq3k+2\alpha_1+2\alpha_2+5\alpha_3+4$. The gain conditions in \eqref{eq:g3} can be satisfied by first selecting any $\beta_1>\gamma_1$ and then selecting $\alpha_2$ sufficiently large, since $\rho_1(\omega)$ is independent of $\alpha_2$ and $\beta_1$. The condition $\beta_1>\gamma_1$ is the same as for state-feedback RISE controllers, and the condition on $\alpha_2$ in \eqref{eq:g3} reduces to the gain condition $\alpha_2>\frac{\gamma_2}{\beta_1-\gamma_1}$ for state-feedback RISE controllers in the absence of the terms involving $\rho_1(\omega)$ and $\lambda_V$. Additionally, let the vector of initial errors $\varsigma_0\in\mathbb R^{4n}$ be defined as $\varsigma_0\triangleq\big[e_1^\top(t_0)\ \ e_2^\top(t_0)\ \ a^\top(t_0)\ \ \eta^\top(t_0)\big]^\top$, and let $W:\mathbb R^{4n}\to\mathbb R_{\ge0}$ be defined as
\begin{align}\label{eq:W}
W(\sigma)\triangleq\Big(&\|\sigma_1\|^2+\|\sigma_2\|^2+\frac{1}{k_e}\big(\|\sigma_4\|^2+2\kappa\|\sigma_1\|\nonumber\\
&+2(\beta_1+\gamma_1)\|\sigma_2\|_1+2\beta_1\|\sigma_3\|_1\big)\Big)^{\frac12}
\end{align}
for all $\sigma=[\sigma_1^\top\ \sigma_2^\top\ \sigma_3^\top\ \sigma_4^\top]^\top\in\mathbb R^{4n}$ with $\sigma_1,\sigma_2,\sigma_3,\sigma_4\in\mathbb R^n$, and the set $\mathcal B\subset\mathbb R^{4n}$ be defined as $\mathcal B\triangleq\{\sigma\in\mathbb R^{4n}:W(\sigma)<\omega\}$.
\begin{theorem}\label{thm:main}
All solutions to \eqref{eq:xtdot}, \eqref{eq:obserr}, \eqref{eq:e1dot}, \eqref{eq:e2dot0}, and \eqref{eq:radot} with $\varsigma_0\in\mathcal B$ satisfy $\|z(t)\|\le W(\varsigma_0)e^{-\lambda_V(t-t_0)}$, $\forall t\in[t_0,\infty)$, provided that the gains $\alpha_1$, $\alpha_2$, $\beta_1$, $k$, $\alpha_3$, and $\beta_2$ are selected according to the gain conditions in \eqref{eq:g1}-\eqref{eq:g6}.
\end{theorem}
\begin{proof}
Let $\xi:I\to\mathbb R^{5n}$ be defined as $\xi(t)\triangleq[x^\top(t)\ \dot x^\top(t)\ \hat x^\top(t)\ \nu^\top(t)\ \mu^\top(t)]^\top$, and let $h:\mathbb R^{5n}\times\mathbb R_{\ge0}\to\mathbb R^{5n}$ denote the right-hand side of the closed-loop dynamics in \eqref{eq:plant}, \eqref{eq:obs1}, \eqref{eq:obs2}, \eqref{eq:u}, and \eqref{eq:mu}. Then, $\dot\xi\overset{\mathrm{a.a.t.}}{\in}K[h](\xi,t)$. Since $\delta=\beta_2-\gamma_0$, the gain condition in \eqref{eq:g6} yields $\alpha_3>\frac{\gamma_1}{\delta}$, $\lambda_a\ge\frac14\alpha_3$, $\delta\ge2\beta_1$, and $c_o\le\frac{\beta_1}{\delta}c_6\le1$. Therefore, Lemmas~\ref{lem:obs}-\ref{lem:bounds} hold. Additionally, $k_e=k(\alpha_1+k)\ge k^2$, and \eqref{eq:g4} yields $k\ge1+\frac{\alpha_2}{2}$, which implies $k^2\ge1+\alpha_2+\frac14\alpha_2^2$. Therefore, $k_e\ge k^2\ge1+\alpha_2$. Consider the function $V_L:I\to\mathbb R_{\ge0}$ defined as
\begin{equation}\label{eq:V}
V_L\triangleq\frac{k_e}{2}e_1^\top e_1+\frac{k_e}{2}e_2^\top e_2+\frac12\eta^\top\eta+\kappa\|e_1\|+P.
\end{equation}
Using \eqref{eq:Pbound}, $V_L$ satisfies
\begin{align}\label{eq:Vbounds}
\frac{k_e}{2}\|z\|^2+\frac12\|\eta\|^2\le V_L\le{}&\frac{k_e}{2}\|z\|^2+\frac12\|\eta\|^2+\kappa\|e_1\|\nonumber\\
&+(\beta_1+\gamma_1)\|e_2\|_1+\beta_1\|a\|_1.
\end{align}
Based on \eqref{eq:Po}-\eqref{eq:a}, $a_i\ge\sqrt{2\delta|\tilde x_i|}$, and $a_i=0$ when $\tilde x_i=0$ and $\tilde e_{2,i}=0$. Therefore, $V_L$ is not a locally Lipschitz function of $\xi$, and the chain rule for differential inclusions based on Clarke's generalized gradient is not applicable. Instead, the time-derivative of $V_L$ is evaluated along the Filippov solutions. Since $U$ is Lipschitz on $\mathbb R\times\mathbb R_{\ge0}$, Lemmas~\ref{lem:obs} and \ref{lem:chi} imply that $V_L$ is locally absolutely continuous on $I$. Therefore, the time-derivative of $V_L$ exists for almost all time. Taking the time-derivative of \eqref{eq:V} and substituting \eqref{eq:e1dot}, \eqref{eq:e2dot}, \eqref{eq:etadot}, and \eqref{eq:Pdot} into the resultant expression yields
\begin{align}\label{eq:Vdot}
\dot V_L\overset{\mathrm{a.a.t.}}{=}{}&k_ee_1^\top(e_2-\alpha_1e_1)-\alpha_2k_ee_2^\top e_2-k\eta^\top\eta\nonumber\\
&+\eta^\top\big(\tilde N+d_2\big)-\alpha_2e_2^\top\big(\beta_1\sat_a(e_2)-N_B\big)\nonumber\\
&-e_2^\top\dot N_B+\big(k_ee_2+\beta_1\sat_a(e_2)-N_B\big)^\top d_1\nonumber\\
&+\sum_{i=1}^n\Big(\beta_1-\frac{\beta_1}{2}\sat^2\Big(\frac{e_{2,i}}{a_i}\Big)\Big)\dot a_i+\kappa\frac{d}{dt}\|e_1\|,
\end{align}
where two pairs of terms are canceled in obtaining \eqref{eq:Vdot}. The term $k_ee_2^\top\eta$ resulting from the substitution of \eqref{eq:e2dot} into $k_ee_2^\top\dot e_2$ is canceled by the term $-k_e\eta^\top e_2$ resulting from the substitution of \eqref{eq:etadot} into $\eta^\top\dot\eta$. Similarly, the term $\eta^\top(\beta_1\sat_a(e_2)-N_B)$ in \eqref{eq:Pdot} is canceled by the term $\eta^\top(N_B-\beta_1\sat_a(e_2))$ resulting from the substitution of \eqref{eq:etadot} into $\eta^\top\dot\eta$. Similar to \eqref{eq:Pdot}, \eqref{eq:Vdot} holds on the set where $a_i=0$ with $\sat(\frac{e_{2,i}}{a_i})=s_i$.

Let $I_D\subseteq I$ denote the time-interval over which $2V_L(t)\le k_e\omega^2$ for all $t\in I_D$. Using \eqref{eq:Vbounds} and $k_e\ge1$ yields $\|z\|\le\omega$ and $\|\eta\|\le k_e\omega$ for all $t\in I_D$, and therefore $\rho_j(\|z\|)\le\rho_j(\omega)$ for all $t\in I_D$ and $j\in\{1,2,3\}$. The terms in \eqref{eq:Vdot} are bounded as follows. Since $y\sat(\frac yb)\ge|y|-\frac14b$ for all $y\in\mathbb R$ and $b>0$, and $e_{2,i}\sat(\frac{e_{2,i}}{a_i})=|e_{2,i}|$ when $a_i=0$, using \eqref{eq:gamma} yields
\begin{align}\label{eq:b1}
&-\alpha_2e_2^\top\big(\beta_1\sat_a(e_2)-N_B\big)-e_2^\top\dot N_B\nonumber\\
&\qquad\le-\big(\alpha_2(\beta_1-\gamma_1)-\gamma_2\big)\|e_2\|_1+\frac14\alpha_2\beta_1\|a\|_1.
\end{align}
Let $\varpi_i\triangleq\beta_1-\frac{\beta_1}{2}\sat^2(\frac{e_{2,i}}{a_i})$, which satisfies $\frac{\beta_1}{2}\le\varpi_i\le\beta_1$. Multiplying the upper bound on $\dot a_i$ in \eqref{eq:adot} by $\varpi_i$, and using $\varpi_i\ge\frac{\beta_1}{2}$ in the negative term, $\varpi_i\le\beta_1$ in the positive term, and $\lambda_a\ge\frac14\alpha_3$ yields
\begin{align*}
\varpi_i\dot a_i&\overset{\mathrm{a.a.t.}}{\le}-\frac{\beta_1}{2}\lambda_aa_i+\beta_1|f_i-f_{B,i}|\\
&\le-\frac18\alpha_3\beta_1a_i+\beta_1|f_i-f_{B,i}|.
\end{align*}
Summing over $i$, and using $a_i\ge0$, \eqref{eq:rhof}, and $\rho_1(\|z\|)\le\rho_1(\omega)$ yields
\begin{align}\label{eq:b2}
&\sum_{i=1}^n\Big(\beta_1-\frac{\beta_1}{2}\sat^2\Big(\frac{e_{2,i}}{a_i}\Big)\Big)\dot a_i\nonumber\\
&\qquad\overset{\mathrm{a.a.t.}}{\le}-\frac18\alpha_3\beta_1\|a\|_1+\beta_1\rho_1(\omega)\|z\|.
\end{align}
The term involving $d_1$ in \eqref{eq:Vdot} is bounded element-wise. Using $|d_{1,i}|\le c_da_i$ from \eqref{eq:d1}, $|e_{2,i}|\le\|e_2\|\le\omega$, $|\sat(\frac{e_{2,i}}{a_i})|\le1$, and $|N_{B,i}|\le\gamma_1$ from \eqref{eq:gamma} yields
\begin{align}
&\big(k_ee_2+\beta_1\sat_a(e_2)-N_B\big)^\top d_1\nonumber\\
&\qquad\le\sum_{i=1}^n\big(k_e|e_{2,i}|+\beta_1+|N_{B,i}|\big)c_da_i\nonumber\\
&\qquad\le k_ec_d\omega\|a\|_1+(\beta_1+\gamma_1)c_d\|a\|_1.\label{eq:b3}
\end{align}
The term involving $\tilde N$ and $d_2$ in \eqref{eq:Vdot} satisfies $\eta^\top(\tilde N+d_2)\le\|\eta\|(\|\tilde N\|+\|d_2\|)$. Adding the bounds in \eqref{eq:d2} and \eqref{eq:Ntilde} and using $\rho_j(\|z\|)\le\rho_j(\omega)$ yields
\begin{align*}
\|\tilde N\|+\|d_2\|\overset{\mathrm{a.a.t.}}{\le}{}&(\rho_3(\omega)+1)\|\eta\|+\alpha_2\|e_2\|\\
&+(\rho_2(\omega)+2\rho_1(\omega))\|z\|\\
&+(\rho_3(\omega)c_d+1)\|a\|_1.
\end{align*}
Multiplying by $\|\eta\|$ and using $\|\eta\|\le k_e\omega$ in the term involving $\|a\|_1$ yields
\begin{align}
\eta^\top\big(\tilde N+d_2\big)\overset{\mathrm{a.a.t.}}{\le}{}&(\rho_3(\omega)+1)\|\eta\|^2+\alpha_2\|\eta\|\|e_2\|\nonumber\\
&+(\rho_2(\omega)+2\rho_1(\omega))\|\eta\|\|z\|\nonumber\\
&+k_e(\rho_3(\omega)c_d+1)\omega\|a\|_1.\label{eq:b4}
\end{align}
Additionally, since $\frac{d}{dt}\|e_1\|=\frac{1}{\|e_1\|}e_1^\top\dot e_1$ when $e_1\ne0$ and $\frac{d}{dt}\|e_1\|\overset{\mathrm{a.a.t.}}{=}0$ on the set where $e_1=0$, substituting \eqref{eq:e1dot} and using the Cauchy-Schwarz inequality yields $\frac{d}{dt}\|e_1\|\overset{\mathrm{a.a.t.}}{\le}-\alpha_1\|e_1\|+\|e_2\|$. Using Young's inequality yields $e_1^\top e_2\le\frac12\|e_1\|^2+\frac12\|e_2\|^2$, $\alpha_2\|\eta\|\|e_2\|\le\frac{\alpha_2}{2}\|\eta\|^2+\frac{\alpha_2}{2}\|e_2\|^2$, and $(\rho_2(\omega)+2\rho_1(\omega))\|\eta\|\|z\|\le\frac12(\rho_2(\omega)+2\rho_1(\omega))^2\|\eta\|^2+\frac12\|z\|^2$. Therefore, substituting \eqref{eq:b1}-\eqref{eq:b4} into \eqref{eq:Vdot} and using $\|z\|\le\|e_1\|+\|e_2\|$, $\|e_2\|\le\|e_2\|_1$, and the definitions of $\kappa$, $\rho$, $c_4$, and $c_5$ yields
\begin{align}\label{eq:strict0}
\dot V_L\overset{\mathrm{a.a.t.}}{\le}{}&-\Big(\Big(\alpha_1-\frac12\Big)k_e-\frac12\Big)\|e_1\|^2\nonumber\\
&-\Big(\Big(\alpha_2-\frac12\Big)k_e-\frac{1+\alpha_2}{2}\Big)\|e_2\|^2\nonumber\\
&-\Big(k-1-\frac{\alpha_2}{2}-\rho(\omega)\Big)\|\eta\|^2-(\alpha_1-1)\kappa\|e_1\|\nonumber\\
&-\big(\alpha_2(\beta_1-\gamma_1)-\gamma_2-2\beta_1\rho_1(\omega)\big)\|e_2\|_1\nonumber\\
&-\Big(\frac18\alpha_3\beta_1-c_4-c_5\omega\Big)\|a\|_1
\end{align}
for all $t\in I_D$. Using the gain conditions in \eqref{eq:g1}-\eqref{eq:g5} and $k_e\ge1+\alpha_2$ in \eqref{eq:strict0} yields
\begin{align}\label{eq:strict}
\dot V_L\overset{\mathrm{a.a.t.}}{\le}{}&-2\lambda_V\Big(\frac{k_e}{2}\|z\|^2+\frac12\|\eta\|^2+\kappa\|e_1\|\nonumber\\
&+(\beta_1+\gamma_1)\|e_2\|_1+\beta_1\|a\|_1\Big)\nonumber\\
\le{}&-2\lambda_VV_L,\qquad\forall t\in I_D,
\end{align}
where the second inequality follows from \eqref{eq:Vbounds}. Since $V_L$ is locally absolutely continuous, solving the differential inequality in \eqref{eq:strict} yields
\begin{equation}\label{eq:Vexp}
V_L(t)\le V_L(t_0)e^{-2\lambda_V(t-t_0)},\qquad\forall t\in I_D.
\end{equation}

Evaluating the upper bound in \eqref{eq:Vbounds} at $t_0$ and using the definition of $\varsigma_0$ yields
\begin{equation}\label{eq:V0}
\sqrt{\frac{2}{k_e}V_L(t_0)}\le W(\varsigma_0),
\end{equation}
where $W(\cdot)$ is defined in \eqref{eq:W}. Since $\varsigma_0\in\mathcal B$, \eqref{eq:Vexp} and \eqref{eq:V0} yield $2V_L(t)\le2V_L(t_0)\le k_eW^2(\varsigma_0)<k_e\omega^2$ for all $t\in I_D$. Therefore, since $V_L$ is continuous, the time-interval $I_D$ can be extended into the entire interval of existence $I$. Furthermore, using \eqref{eq:Vbounds}, \eqref{eq:Vexp}, and \eqref{eq:V0}, $\|z(t)\|$ can be upper-bounded as
\begin{equation}\label{eq:zbound}
\|z(t)\|\le\sqrt{\frac{2}{k_e}V_L(t_0)}e^{-\lambda_V(t-t_0)}\le W(\varsigma_0)e^{-\lambda_V(t-t_0)}
\end{equation}
for all $t\in I$. Based on \eqref{eq:Pbound}, \eqref{eq:V}, and \eqref{eq:Vexp}, $e_1,e_2,\eta,a\in\mathcal L_\infty$. Therefore, Lemmas~\ref{lem:obs} and \ref{lem:chi} imply that $\tilde x,\tilde e_2,\chi\in\mathcal L_\infty$, and \eqref{eq:e2tilde} and \eqref{eq:eta} imply that $\hat e_2,\zeta\in\mathcal L_\infty$. Since $x_d,\dot x_d\in\mathcal L_\infty$, using \eqref{eq:e1} and \eqref{eq:e2} yields $x,\dot x\in\mathcal L_\infty$, and \eqref{eq:xtilde} yields $\hat x\in\mathcal L_\infty$. Using \eqref{eq:gamma} and \eqref{eq:rhof} yields $f(x,\dot x,t)\in\mathcal L_\infty$, and therefore \eqref{eq:ra2} yields $\mu\in\mathcal L_\infty$. Additionally, \eqref{eq:e2hat} yields $\nu\in\mathcal L_\infty$, and \eqref{eq:u} and \eqref{eq:Shat} yield $\hat f,u\in\mathcal L_\infty$. Since $(\xi,t)\mapsto K[h](\xi,t)$ is a locally bounded mapping, and $\xi$ is precompact (i.e., bounded over any interval $I$), invoking \cite[Lemma 3.3 and Remark 3.4]{kamalapurkar2020} rules out the possibility of solutions escaping in finite time. Therefore, $I=[t_0,\infty)$. Thus, the exponential convergence in \eqref{eq:zbound} holds for all $t\in[t_0,\infty)$.
\end{proof}
\begin{remark}\label{rem:semiglobal}
When $\hat x(t_0)=x(t_0)$, the set of stabilizing initial conditions can be made arbitrarily large by the selection of the gains. Specifically, $\hat x(t_0)=x(t_0)$ yields $\tilde x(t_0)=0$, and therefore $a_i(t_0)=|\tilde e_{2,i}(t_0)|$, $\chi(t_0)=0$, and $\eta(t_0)=\varphi_0-ke_2(t_0)$ based on \eqref{eq:Vo}, \eqref{eq:a}, \eqref{eq:chi}, \eqref{eq:ra2}, and \eqref{eq:eta}, where $\varphi_0\triangleq f(x(t_0),\dot x(t_0),t_0)-\mu(t_0)$. Using $\frac12\|\eta(t_0)\|^2\le\|\varphi_0\|^2+k^2\|e_2(t_0)\|^2$ and $k^2\le k_e$ in \eqref{eq:W} yields
\begin{align*}
W^2(\varsigma_0)\le{}&\|e_1(t_0)\|^2+3\|e_2(t_0)\|^2+\frac{2}{k_e}\big(\|\varphi_0\|^2+\kappa\|e_1(t_0)\|\\
&+(\beta_1+\gamma_1)\|e_2(t_0)\|_1+\beta_1\|\tilde e_2(t_0)\|_1\big),
\end{align*}
where the right-hand side is independent of the observer gains. Consider any $\varrho\in\mathbb R_{>0}$, and let $\omega=3\varrho$. The gains $\alpha_1$, $\beta_1$, and $\alpha_2$ can be selected in that order according to \eqref{eq:g1}-\eqref{eq:g3}, since $\rho_1(\omega)$ is independent of $\alpha_2$ and $\beta_1$. Subsequently, $k$ can be selected to satisfy \eqref{eq:g4} and $k_e>\frac{1}{3\varrho}\big(\varrho+\kappa+(2\beta_1+\gamma_1)\sqrt n\big)$, since $\rho(\omega)$ and $\kappa$ are independent of $k$. Then, using $\|\cdot\|_1\le\sqrt n\|\cdot\|$ yields $W(\varsigma_0)<\omega$ for all initial conditions that satisfy $\big\|\big[e_1^\top(t_0)\ \ e_2^\top(t_0)\ \ \tilde e_2^\top(t_0)\ \ \varphi_0^\top\big]^\top\big\|\le\varrho$. Finally, the observer gains $\alpha_3$ and $\beta_2$ can be selected according to \eqref{eq:g5} and \eqref{eq:g6}.
\end{remark}
\begin{remark}\label{rem:learning}
Based on \eqref{eq:ra2} and \eqref{eq:eta}, $f(x,\dot x,t)-\mu=\eta+ke_2-\beta_1\chi$, and therefore \eqref{eq:Shat} and \eqref{eq:e2tilde} yield $f(x,\dot x,t)-\hat f=\eta+k\tilde e_2-\beta_1\chi$. Since $|\chi_i|\le\frac{1}{\delta}a_i$ and $|\tilde e_{2,i}|\le a_i$, \eqref{eq:Pbound}, \eqref{eq:V}, and \eqref{eq:Vexp} imply that $\|f(x,\dot x,t)-\mu\|$ and $\|f(x,\dot x,t)-\hat f\|$ exponentially converge to zero. Therefore, similar to state-feedback RISE controllers, the RISE term $\hat f$ implicitly learns the uncertainty $f$.
\end{remark}

\section{Simulation}\label{sec:sim}
Two example systems were simulated to provide an empirical demonstration of the developed controller, and the results are compared with two baseline controllers. The first baseline controller is the developed controller with $\beta_1=0$ in \eqref{eq:mu}, which removes the signum term from the RISE term and retains the observer. The second baseline controller is the state-feedback RISE controller obtained from \eqref{eq:u}-\eqref{eq:mu} by replacing $\hat e_2$ with $e_2$, which uses velocity measurements and indicates the performance attainable when velocity measurements are available. For both systems, the observer and the RISE term are initialized as $\hat x(0)=x(0)$, $\nu(0)=\dot x_d(0)$, and $\mu(0)=0$. The parameters used for the developed and baseline controllers are listed in Table~\ref{tab:gains}. As is standard in Lyapunov-based analyses, the gain conditions in \eqref{eq:g1}-\eqref{eq:g6} are sufficient and not necessary, since they are obtained using upper bounds on the uncertainty and the reference trajectory. Therefore, the gains in Table~\ref{tab:gains} were tuned for performance. The closed-loop systems are integrated using a fourth-order Runge-Kutta method with a step size of $0.1$ $\mu$s.

\begin{table}[t]
\caption{Controller Parameters}
\label{tab:gains}\centering
\setlength{\tabcolsep}{5pt}
\begin{tabular}{lcccccc}
\toprule
System & $\alpha_1$ & $\alpha_2$ & $k$ & $\beta_1$ & $\alpha_3$ & $\beta_2$\\
\midrule
Two-link manipulator & $3$ & $5$ & $10$ & $40$ & $50$ & $60$\\
Underwater vehicle & $1$ & $2$ & $3$ & $3$ & $20$ & $10$\\
\bottomrule
\end{tabular}
\end{table}

\subsection{Two-Link Manipulator}
The two-link manipulator in \cite{dequeiroz1997} is considered, which is modeled as
\begin{equation}\label{eq:robot}
M(x)\ddot x+V_m(x,\dot x)\dot x+F_d\dot x=\tau+\tau_d(t),
\end{equation}
where $x=[x_1\ x_2]^\top$ denotes the joint angles, $\tau\in\mathbb R^2$ denotes the joint torques,
\begin{align*}
M(x)&=\begin{bmatrix}p_1+2p_3\cos(x_2)&p_2+p_3\cos(x_2)\\p_2+p_3\cos(x_2)&p_2\end{bmatrix},\\
V_m(x,\dot x)&=\begin{bmatrix}-p_3\sin(x_2)\dot x_2&-p_3\sin(x_2)(\dot x_1+\dot x_2)\\p_3\sin(x_2)\dot x_1&0\end{bmatrix},
\end{align*}
$F_d=\mathrm{diag}(5.3,\,1.1)$ N$\cdot$m$\cdot$s, $p_1=3.473$ kg$\cdot$m$^2$, $p_2=0.196$ kg$\cdot$m$^2$, $p_3=0.242$ kg$\cdot$m$^2$, and $\tau_d(t)=2[\sin(1.5t)\ \cos(1.5t)]^\top$ N$\cdot$m. The inertia matrix is known, and the torque is computed as $\tau=M(x)u$. Therefore, \eqref{eq:robot} can be expressed in the form of \eqref{eq:plant} with $f(x,\dot x,t)=M^{-1}(x)(\tau_d(t)-V_m(x,\dot x)\dot x-F_d\dot x)$, which is unknown and depends on the unknown velocity. The reference trajectory is $x_d(t)=0.25e^{-\sin(t)}[\sin(t)\ \cos(t)]^\top$ rad, for which the bounds in \eqref{eq:gamma} are $\gamma_0=18.5$, $\gamma_1=29.8$, and $\gamma_2=53.4$. The states are initialized as $x(0)=x_d(0)+[1\ -1]^\top$ rad and $\dot x(0)=[0.5\ -0.5]^\top$ rad/s, i.e., the norm of the initial tracking error is $81$ deg. The simulation is performed for 20 s.

\begin{figure*}[t]
\centering\includegraphics[width=0.94\textwidth]{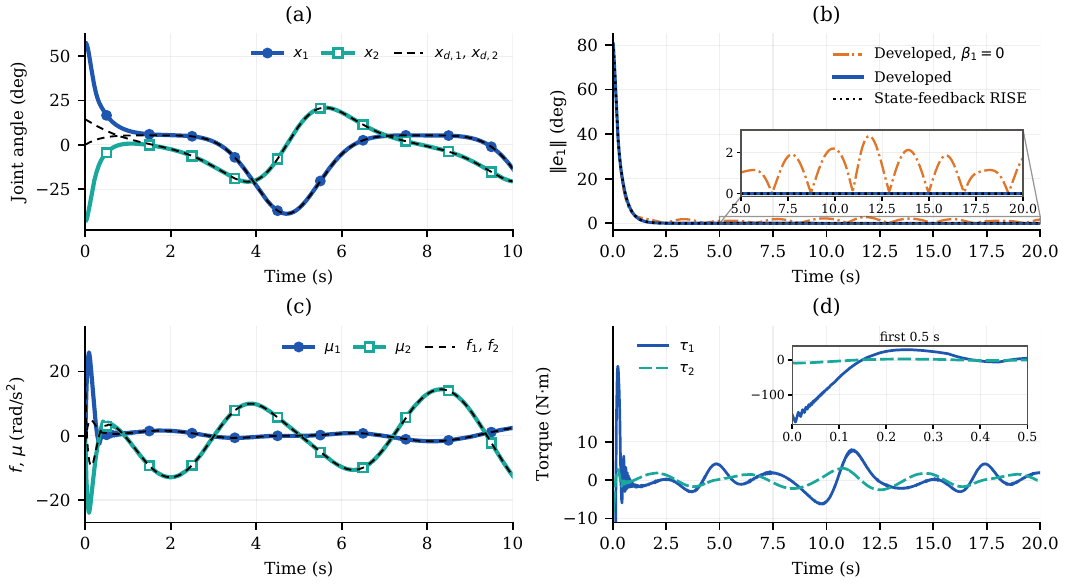}
\caption{Two-link manipulator simulation results. (a) Joint angles and reference trajectory with the developed controller. (b) Tracking error norm $\|e_1\|$ with the developed and baseline controllers, where the inset shows the interval between 5 and 20 s. (c) Elements of the uncertainty $f(x,\dot x,t)$ and of $\mu$ with the developed controller. (d) Joint torques with the developed controller, where the inset shows the first 0.5 s.}
\label{fig:sim}
\end{figure*}
\begin{table}[t]
\caption{Performance Comparison for the Two-Link Manipulator}
\label{tab:sim}\centering
\setlength{\tabcolsep}{2.5pt}
\begin{tabular}{lccc}
\toprule
Controller & $\|e_1\|_{\mathrm{RMS}}$ (deg) & $\|\dot e_1\|_{\mathrm{RMS}}$ (deg/s) & $\|\tau\|_{\mathrm{RMS}}$ (N$\cdot$m)\\
\midrule
Developed & $8.80\times10^{-4}$ & $3.50\times10^{-3}$ & $3.22$\\
Developed, $\beta_1=0$ & $1.44$ & $2.33$ & $3.24$\\
State-feedback RISE & $2.52\times10^{-9}$ & $2.57\times10^{-8}$ & $3.22$\\
\bottomrule
\end{tabular}
\end{table}

Fig.~\ref{fig:sim} shows the plots of the joint angles, the tracking error norm $\|e_1\|$ with the developed and baseline controllers, the uncertainty and $\mu$, and the joint torques, and the corresponding RMS tracking error and torque norms computed between 10 and 20 s are shown in Table~\ref{tab:sim}. As evident from Fig.~\ref{fig:sim}(a) and (b), the joint angles converge to the reference trajectory, and $\|e_1\|$ decreases from $81$ deg to less than $1$ deg in $1.45$ s with the developed controller and with the state-feedback RISE controller. The joint angles obtained with these two controllers differ by at most $3.6\times10^{-3}$ deg over the simulation, i.e., the developed controller recovers the transient response of the state-feedback RISE controller without velocity measurements. As evident from the inset in Fig.~\ref{fig:sim}(b), the tracking error with $\beta_1=0$ does not converge, because the right-hand side of \eqref{eq:mu} reduces to a linear function of $\hat e_2$, which cannot compensate for the time-varying uncertainty. The RMS tracking error is $1.44$ deg with $\beta_1=0$ and $8.80\times10^{-4}$ deg with the developed controller. Therefore, the signum term in \eqref{eq:mu} reduces the RMS tracking error by three orders of magnitude with approximately the same RMS torque norm ($3.22$ N$\cdot$m and $3.24$ N$\cdot$m, respectively).

The RMS tracking error with the developed controller in Table~\ref{tab:sim} is higher than the RMS tracking error with the state-feedback RISE controller. The difference is determined by the integration step size, because the signum function in \eqref{eq:obs2} is evaluated at discrete time-instants, and the resulting estimation error $\tilde e_2$ appears in the argument of the signum function in \eqref{eq:mu}. Repeating the simulation with step sizes of $10$ $\mu$s, $1$ $\mu$s, and $0.1$ $\mu$s yields RMS tracking errors of $1.35\times10^{-2}$ deg, $3.46\times10^{-3}$ deg, and $8.80\times10^{-4}$ deg, respectively, and the RMS value of $\|\tilde e_2\|$ decreases from $2.14\times10^{-3}$ rad/s to $1.09\times10^{-4}$ rad/s. Thus, the tracking error decreases with the step size, which is consistent with the exponential convergence in Theorem~\ref{thm:main}.

The estimation error norm $\|\tilde e_2\|$ decreases from $0.35$ rad/s to less than $0.01$ rad/s in $0.1$ s. As evident from Fig.~\ref{fig:sim}(c), $\mu$ converges to the uncertainty, and $\|f(x,\dot x,t)-\mu\|$ is less than $1$ rad/s$^2$ after $0.53$ s. The RMS value of $\|f(x,\dot x,t)-\mu\|$ between 10 and 20 s is $3.0\times10^{-2}$ rad/s$^2$, whereas the norm of the uncertainty is as large as $18.5$ rad/s$^2$. Therefore, $\mu$ learns the uncertainty without a model of the centripetal-Coriolis effects, friction, and disturbances, as stated in Remark~\ref{rem:learning}. The joint torques in Fig.~\ref{fig:sim}(d) are continuous. The peak torque norm with the developed controller is $179$ N$\cdot$m and occurs at $7$ ms during the transient of the observer, in comparison with $173$ N$\cdot$m at the initial time with the state-feedback RISE controller, and the torque norm is less than $8.3$ N$\cdot$m after $0.5$ s.

\subsection{Unmanned Underwater Vehicle}
The second system is an unmanned underwater vehicle (UUV) with six degrees of freedom \cite{fossen1994}, which is modeled as
\begin{align}
\dot x&=J(x)v_b,\label{eq:uuvkin}\\
M\dot v_b+C(v_b)v_b+D(v_b)v_b&=\tau,\label{eq:uuvdyn}
\end{align}
where $x=[x_1\ \ldots\ x_6]^\top$ contains the earth-fixed position $[x_1\ x_2\ x_3]^\top$ and the roll, pitch, and yaw angles $[x_4\ x_5\ x_6]^\top$, $v_b\in\mathbb R^6$ denotes the body-fixed linear and angular velocities, and $\tau\in\mathbb R^6$ denotes the body-fixed forces and moments. The matrix $J(x)\triangleq\mathrm{blkdiag}(R(x),T(x))$ contains the rotation matrix $R(x)\in\mathbb R^{3\times3}$ from the body-fixed frame to the earth-fixed frame and the matrix $T(x)\in\mathbb R^{3\times3}$ that relates the body-fixed angular velocity to the Euler angle rates \cite{fossen1994}, and $J(x)$ is invertible for $|x_5|<\frac{\pi}{2}$. Additionally, $M=\mathrm{diag}(m_1,\ldots,m_6)$, $D(v_b)=\mathrm{diag}(d_{11}+d_{12}|v_{b,1}|,\ldots,d_{61}+d_{62}|v_{b,6}|)$, and
\[
C(v_b)=\begin{bmatrix}0_{3\times3}&-S(M_1v_{b}^{l})\\-S(M_1v_{b}^{l})&-S(M_2v_{b}^{a})\end{bmatrix},
\]
where $v_b^l,v_b^a\in\mathbb R^3$ denote the first and the last three elements of $v_b$, respectively, $M_1=\mathrm{diag}(m_1,m_2,m_3)$, $M_2=\mathrm{diag}(m_4,m_5,m_6)$, and $S(y)\in\mathbb R^{3\times3}$ denotes the skew-symmetric matrix that satisfies $S(y)w=y\times w$ for all $y,w\in\mathbb R^3$. The parameters are $(m_1,\ldots,m_6)=(215,265,265,40,80,80)$, $(d_{11},\ldots,d_{61})=(70,100,200,30,50,50)$, and $(d_{12},\ldots,d_{62})=(100,200,50,50,100,100)$ in SI units, and the vehicle is neutrally buoyant. Only the position and the Euler angles can be measured, i.e., $v_b$ is unknown. The inertia matrix is known, and the forces and moments are computed as $\tau=MJ^{-1}(x)u$. Therefore, taking the time-derivative of \eqref{eq:uuvkin} and substituting \eqref{eq:uuvdyn} yields the form of \eqref{eq:plant} with
\[
f(x,\dot x,t)=\dot J(x,\dot x)v_b-J(x)M^{-1}\big(C(v_b)v_b+D(v_b)v_b\big),
\]
where $v_b=J^{-1}(x)\dot x$. The uncertainty therefore includes the Coriolis and centripetal effects, the linear and quadratic hydrodynamic damping, and the kinematic term $\dot Jv_b$, all of which depend on the unknown velocity. The quadratic damping terms $|v_{b,i}|v_{b,i}$ are continuously differentiable with a locally Lipschitz gradient, so that $N_B$ is Lipschitz continuous and the bounds in \eqref{eq:gamma}, \eqref{eq:rhof}, and \eqref{eq:Ntilde} hold for almost all time. The reference trajectory is the helix $x_d(t)=[2\cos(0.5t)\ \ 2\sin(0.5t)\ \ 0.1t\ \ 0\ \ 0\ \ -0.125t]^\top$, with the position in m and the angles in rad, for which the bounds in \eqref{eq:gamma} are $\gamma_0=1.14$, $\gamma_1=0.71$, and $\gamma_2=0.80$. The elements $x_{d,3}$ and $x_{d,6}$ of the reference trajectory are unbounded. Since $f$ does not depend on the position $[x_1\ x_2\ x_3]^\top$ and is periodic in the yaw angle $x_6$, the bounds in \eqref{eq:gamma}, \eqref{eq:rhof}, and \eqref{eq:Ntilde} hold uniformly in time on any set where the pitch angle satisfies $|x_5|\le\bar\theta$ with $\bar\theta<\frac{\pi}{2}$, in which $J(x)$ is nonsingular. The states are initialized as $x(0)=[-0.5\ -0.5\ -0.5\ \ 0\ \ 0\ \ 0]^\top$ and $v_b(0)=0$, i.e., the norm of the initial position tracking error is $2.60$ m. The simulation is performed for 40 s.

\begin{figure*}[t]
\centering\includegraphics[width=0.94\textwidth]{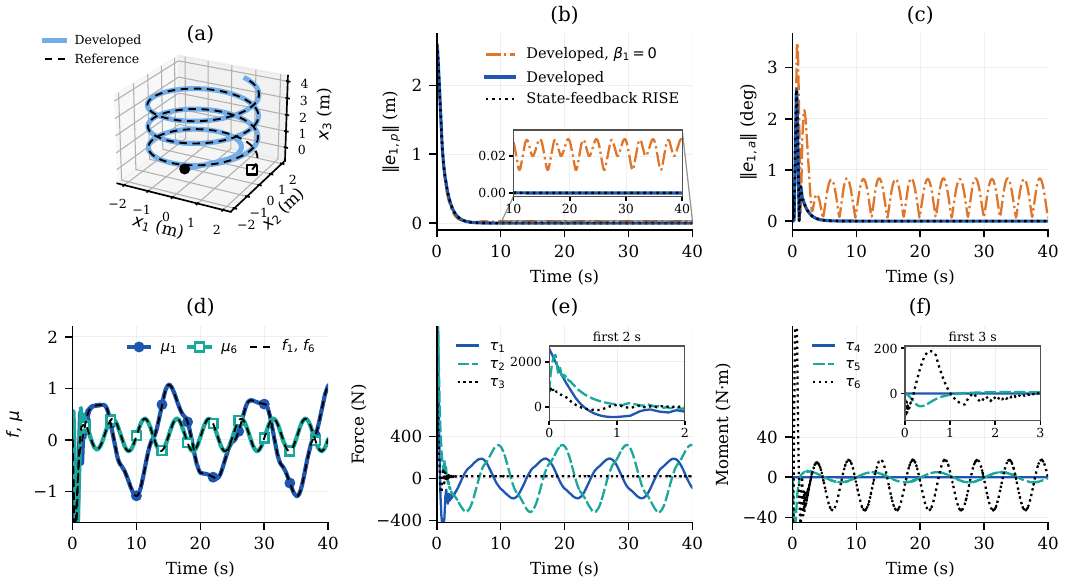}
\caption{UUV simulation results. (a) Path of the vehicle and reference path with the developed controller, where the circle and the square denote the initial position of the vehicle and of the reference, respectively. (b) Position tracking error norm $\|e_{1,p}\|$ with the developed and baseline controllers, where the inset shows the interval between 10 and 40 s. (c) Attitude tracking error norm $\|e_{1,a}\|$ with the developed and baseline controllers. (d) First and sixth elements of the uncertainty $f(x,\dot x,t)$ and of $\mu$ with the developed controller, in m/s$^2$ and rad/s$^2$, respectively. (e) Forces with the developed controller, where the inset shows the first 2 s. (f) Moments with the developed controller, where the inset shows the first 3 s.}
\label{fig:uuv}
\end{figure*}
\begin{table}[t]
\caption{Performance Comparison for the UUV}
\label{tab:uuv}\centering
\setlength{\tabcolsep}{3pt}
\begin{tabular}{lcccc}
\toprule
Controller & $\|e_{1,p}\|_{\mathrm{RMS}}$ & $\|e_{1,a}\|_{\mathrm{RMS}}$ & $\|\tau_p\|_{\mathrm{RMS}}$ & $\|\tau_a\|_{\mathrm{RMS}}$\\
 & (m) & (deg) & (N) & (N$\cdot$m)\\
\midrule
Developed & $3.84\times10^{-6}$ & $1.01\times10^{-4}$ & $253.2$ & $19.70$\\
Developed, $\beta_1=0$ & $2.33\times10^{-2}$ & $0.59$ & $258.1$ & $21.47$\\
State-feedback RISE & $1.42\times10^{-9}$ & $9.64\times10^{-8}$ & $253.2$ & $19.69$\\
\bottomrule
\end{tabular}
\end{table}

Let $e_{1,p},e_{1,a}\in\mathbb R^3$ denote the first and the last three elements of $e_1$, respectively, i.e., the position and attitude tracking errors, and let $\tau_p,\tau_a\in\mathbb R^3$ denote the forces and the moments in $\tau$, respectively. Fig.~\ref{fig:uuv} shows the plots of the path of the vehicle, the position and attitude tracking error norms with the developed and baseline controllers, the uncertainty and $\mu$, and the forces and moments, and the corresponding RMS values computed between 20 and 40 s are shown in Table~\ref{tab:uuv}. As evident from Fig.~\ref{fig:uuv}(a) and (b), the vehicle converges to the reference path, and $\|e_{1,p}\|$ decreases from $2.60$ m to less than $1$ cm in $5.5$ s with the developed controller and with the state-feedback RISE controller. The positions obtained with these two controllers differ by at most $1.4$ cm over the simulation. As evident from the inset in Fig.~\ref{fig:uuv}(b) and from Fig.~\ref{fig:uuv}(c), the tracking errors with $\beta_1=0$ do not converge, and the corresponding RMS position and attitude tracking errors are $2.33\times10^{-2}$ m and $0.59$ deg, respectively. The developed controller yields RMS position and attitude tracking errors of $3.84\times10^{-6}$ m and $1.01\times10^{-4}$ deg, respectively, with a lower RMS control effort than the controller with $\beta_1=0$. Similar to the two-link manipulator, repeating the simulation with step sizes of $10$ $\mu$s, $1$ $\mu$s, and $0.1$ $\mu$s yields RMS position tracking errors of $6.84\times10^{-5}$ m, $1.63\times10^{-5}$ m, and $3.84\times10^{-6}$ m, respectively. As evident from Fig.~\ref{fig:uuv}(d), $\mu$ converges to the uncertainty, which is due to the Coriolis and centripetal effects, the hydrodynamic damping, and the kinematics. The forces and moments in Fig.~\ref{fig:uuv}(e) and (f) are continuous. The peak force norm with the developed controller is $3190$ N and occurs at $64$ ms during the transient of the observer, in comparison with $3522$ N at the initial time with the state-feedback RISE controller.

\section{Conclusion}
An OFB RISE controller is developed using a new design strategy in which the unknown auxiliary error is replaced by an estimate obtained from a velocity observer. The observer error system is shown to be a RISE error system, and an auxiliary signal is constructed to convert the signum function of the estimated auxiliary error into a saturation function of the unknown auxiliary error. As a result, we were able to construct a new P-function and a Lyapunov-based analysis that yields exponential convergence of the tracking errors, where the set of stabilizing initial conditions can be made arbitrarily large by the selection of the gains. Comparative simulation results on a two-link manipulator and a UUV are provided to demonstrate the performance of the developed method. For both systems, the developed method yields an RMS tracking error that is at least three orders of magnitude lower than the RMS tracking error obtained when the signum term is removed from the controller.

The development in this article considers a known control effectiveness. Future work may explore an extension to systems with an uncertain inertia matrix, where the control input does not cancel in the observer error system, and to sampled-data implementations.

\vspace{-6pt}
\section*{Acknowledgment}
The author conceived the approach in this article, including the auxiliary signal and the P-function. Under the direction of the author, Claude \cite{claude} and ChatGPT \cite{chatgpt} assisted with the algebraic manipulations in Sections~\ref{sec:design} and \ref{sec:stability}, which were machine-checked using the Lean 4 proof assistant,\footnote{Code and Lean 4 verification files: \url{https://github.com/patilomkarsudhir/Output-Feedback-RISE-Controllers}} proofreading and editing of the text of all sections, the simulation code, and the figures in Sections~\ref{sec:stability} and \ref{sec:sim}. The author verified all results and is responsible for the content of the article.

\bibliographystyle{IEEEtran}
\bibliography{references}

\begin{IEEEbiography}[{\includegraphics[width=1in,height=1.25in,clip,keepaspectratio]{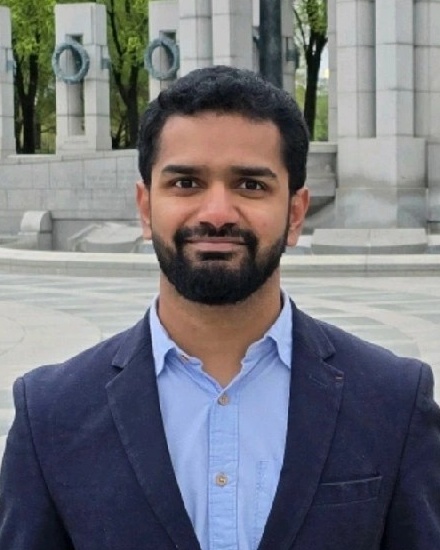}}]{Omkar Sudhir Patil}
received the B.Tech. degree in Production and Industrial Engineering from the Indian Institute of Technology Delhi, New Delhi, India, in 2018, and the M.S. and Ph.D. degrees in Mechanical Engineering from the University of Florida, Gainesville, FL, USA, in 2022 and 2023, respectively. He is currently an Assistant Professor with the Department of Electrical and Computer Engineering at Louisiana State University, Baton Rouge, LA, USA. Prior to joining LSU, he was a Research Scientist with the University of Florida. His research interests include nonlinear and adaptive control, learning-based control, neural network-based system identification and control, multi-agent systems, and safety-critical autonomous systems.
\end{IEEEbiography}
\end{document}